\documentclass[twocolumn]{aastex7}

\usepackage{bm}
\usepackage{float}  
\usepackage{amsmath}
\usepackage{amsbsy}
\usepackage{array}
\usepackage{url}
\usepackage{placeins}
\usepackage{multirow} 
\begin{document}

\title{\texttt{GLEAM}: A Fast Gaia-oriented C-based Software Package for Multi-observable Keplerian Orbit Fitting}

\author{Yutan Lv}
\affiliation{CAS Key Laboratory of Planetary Sciences, Purple Mountain Observatory, Chinese Academy of Sciences, Nanjing 210023, China;jijh@pmo.ac.cn}
\affiliation{School of Astronomy and Space Science, University of Science and Technology of China, Hefei 230026, China}
\email{ytlv@pmo.ac.cn}
\author{Chunhui Bao}
\affiliation{CAS Key Laboratory of Planetary Sciences, Purple Mountain Observatory, Chinese Academy of Sciences, Nanjing 210023, China;jijh@pmo.ac.cn}
\affiliation{School of Astronomy and Space Science, University of Science and Technology of China, Hefei 230026, China}
\email{baoch@pmo.ac.cn}
\author{Kai Sun}
\affiliation{Department of Physics, Anhui Normal University, Wuhu, Anhui 241002, China; jins@ahnu.edu.cn}
\email{jins@ahnu.edu.cn}
\author{Sheng Jin}
\affiliation{Department of Physics, Anhui Normal University, Wuhu, Anhui 241002, China; jins@ahnu.edu.cn}
\email[show]{jins@ahnu.edu.cn}
\author{Jianghui Ji}
\affiliation{CAS Key Laboratory of Planetary Sciences, Purple Mountain Observatory, Chinese Academy of Sciences, Nanjing 210023, China;jijh@pmo.ac.cn}
\affiliation{School of Astronomy and Space Science, University of Science and Technology of China, Hefei 230026, China}
\affiliation{CAS Center for Excellence in Comparative Planetology, Hefei 230026, China}
\email[show]{jijh@pmo.ac.cn}

\correspondingauthor{Jianghui Ji and Sheng Jin} 

\begin{abstract}

We present \texttt{GLEAM}, a C-based software package for Gaia-oriented Keplerian orbit fitting that combines radial velocities (RV), direct-imaging relative astrometry (IMG), two-dimensional absolute astrometry (AST), and one-dimensional Gaia-like along-scan astrometry (AL) within a unified orbital and likelihood framework. These observables are treated as different projections of a common Keplerian state, enabling joint orbital characterization of single- and multi-companion systems. The AL module directly models along-scan measurements using scan angles and parallax factors, with analytical marginalization over linear astrometric parameters to reduce the sampling dimensionality. The sampling engine employs the Nii-C automatic parallel-tempering Markov Chain Monte Carlo algorithm to efficiently explore high-dimensional and potentially multimodal orbital posteriors. We also develop Gaia-like astrometric simulators for generating synthetic two-dimensional and one-dimensional astrometric data to validate orbit-fitting methods. We demonstrate the package using five planetary systems: Gaia-4, HD~164604, HD~206893, $\beta$~Pictoris, and GJ~3512, covering various combinations of astrometric, RV, and imaging observations. \texttt{GLEAM} provides a fast and flexible first-stage tool for characterizing Gaia exoplanet candidates and generating initial orbital solutions for subsequent dynamical analyses.
\end{abstract}


\section{Introduction}


Exoplanet studies have increasingly shifted from the discovery of individual planets to the characterization of planetary system architectures. A comprehensive understanding of these systems requires precise constraints on their three-dimensional orbital configurations, dynamical masses, and 
long-term dynamical evolution \citep{Sozzetti2023,Chauvin2023,GaiaSozzetti2026}.

Astrometry plays a central role in the orbital characterization of planetary systems. By measuring the motion of a host star across the plane of the sky, astrometry provides direct constraints on the inclination and orientation of an orbit, thereby breaking the \(M\sin i\) degeneracy inherent in radial velocity measurements \citep{Sozzetti2023}. The Gaia mission has significantly advanced this capability, enabling the determination of orbital parameters and dynamical masses for large samples of companions, ranging from stellar binaries and brown dwarfs to massive exoplanets \citep{Perryman2014,GaiaArenou2023,Holl2023}. Gaia DR3 demonstrated the scientific potential of this approach by releasing approximately \(8\times10^5\) non-single-star (NSS) solutions, including orbital and acceleration solutions \citep{GaiaArenou2023,Holl2023}. Gaia DR4 further expands this capability with a substantially enlarged set of NSS solutions and a dedicated exoplanet candidate catalogue, opening new opportunities to investigate companion demographics and the architectures of multiple systems \citep{GaiaSegransan2026,GaiaSozzetti2026,GaiaCollaboration2026DR4Summary}. Nevertheless, Gaia-only orbital solutions may be affected by false-positive detections, photocenter motion in unresolved binaries, calibration systematics, and ambiguities arising from incomplete orbital characterization \citep{Holl2023,Marcussen2023}.

Direct imaging provides a complementary observational perspective by resolving companions and constraining their relative positions on the plane of the sky, thereby providing important constraints on their orbital configurations \citep{Chauvin2023}. The combination of complementary observables has long proven effective in determining companion orbits and dynamical masses. Early examples include the joint RV and astrometric analysis of GJ~876~b \citep{Benedict2002} and the combination of RV and direct imaging observations for HD~4747~B \citep{Crepp2016HD4747}. The $\beta$~Pictoris system provides a particularly illustrative example of this approach. Joint analyses of relative astrometry, RV, and absolute astrometry have constrained the orbit and dynamical mass of $\beta$~Pic~b \citep{Bonnefoy2014BetaPic,Dupuy2019BetaPic}, whereas $\beta$~Pic~c was initially identified through RV measurements and subsequently confirmed by interferometric imaging \citep{Lagrange2019BetaPic,Nowak2020BetaPic}. More recent systems, including HIP~99770~b, Eps~Ind~Ab, and HD~33632~Ab, further demonstrate the capability of combining astrometry, RV, and direct imaging to characterize substellar companions and planetary systems \citep{Currie2023,Matthews2024,ElMorsy2025}.

The release of Gaia DR4, based on 66 months of observations, represents an important advance in epoch-level astrometric orbit modeling. In addition to an expanded set of catalogue-level orbital solutions, DR4 provides individual astrometric measurements, including along-scan (AL) coordinates, associated uncertainties, scan angles, and parallax factors \citep{GaiaCollaboration2026DR4Summary,Hernandez2026DR4}. These epoch-level data enable direct modeling of the astrometric observables and their joint analysis with complementary measurements, such as radial velocities (RVs) and relative astrometry \citep{Wallace2025,GaiaSozzetti2026}. This capability opens new opportunities for independent orbital solutions and systematic assessments of catalogue-level results \citep{Sahlmann2026DR4}, while motivating the development of efficient and flexible tools for multi-observable orbital fitting.

Future space astrometry gives similar motivation. The proposed Closeby Habitable Exoplanet Survey (CHES) mission aims at microarcsecond-level relative astrometry of nearby solar-type stars
\citep{Ji:2022:RAA,Ji2024CHES}. Recent CHES studies have examined stellar activity noise, detection efficiency, target-star observing strategies, synergy with RV and direct imaging, and angular-separation-based astrometric modeling
\citep{Bao2024CHESI,Tan2024CHESII,Huang2025CHESIII,Bao2025CHESIV,Tan2026CHESV}. The Chinese Space Station Telescope (CSST) is also expected to provide wide-field imaging and astrometry complementary to Gaia for fainter sources
\citep{Fu2023CSSTAstrometry,CSSTCollaboration2026}.

Several publicly available packages support exoplanet orbit fitting. RadVel models radial-velocity time series \citep{Fulton2018}, while \texttt{orbitize!} supports orbit fitting of directly imaged companions with Orbits for the Impatient (OFTI) and MCMC methods \citep{Blunt2020,Blunt2024}. ExoSOFT fits astrometric and radial-velocity data \citep{Mede2017ExoSOFT}. orvara combines radial velocities, relative astrometry, and Hipparcos--Gaia absolute astrometry \citep{Brandt2021}. Octofitter provides a flexible framework for direct imaging, radial velocities, and proper-motion anomalies \citep{Thompson2023}. EXOFASTv2, pyaneti, and juliet support transit and radial-velocity modeling \citep{Eastman2019EXOFASTv2,Barragan2019Pyaneti,Espinoza2019Juliet}. GaiaPMEX uses Gaia DR3 proper-motion anomalies and astrometric goodness-of-fit information to search for substellar companions \citep{Kiefer2025}.

Here we provide \texttt{GLEAM}, a C-based Keplerian orbit-fitting package for Gaia-oriented multi-method analyses. It combines RV, IMG, AST, and AL within a common orbital model and is intended for initial orbital characterization and large-sample screening. Our major focus is the joint modeling of astrometric and RV observables within the existing Nii-C sampling framework. We also develop Gaia-like astrometric simulators for validation.

The remainder of this work is organized as follows.
Section~\ref{sec:model} describes the software architecture, sampling method, and Keplerian observation models.
Section~\ref{sec:simulation} describes the Gaia-like astrometric simulators.
Section~\ref{sec:examples} presents representative fitting examples.
Section~\ref{sec:performance} discusses computational performance, and Section~\ref{sec:summary} summarizes the results and limitations.

\section{The GLEAM Software}\label{sec:model}

\subsection{Software Architecture and MCMC Sampling}

\texttt{GLEAM} adopts a modular architecture in which the likelihood contributions of RV, IMG, AST, and AL are implemented separately. 
Given the number of companions and the selected data types, the generator scripts produce the corresponding likelihood (\texttt{user\_logll.c}) and prior (\texttt{user\_prior.c}) source files, configuration file (\texttt{input.ini}), and README documentation.
Users can customize the prior distributions, parameter bounds, and sampling settings.
Additional prior distributions can be implemented by modifying the generated \texttt{user\_prior.c} file and recompiling the code.

Posterior sampling is performed using \texttt{Nii-C}, a C-based parallel-tempering MCMC framework parallelized with the Message Passing Interface (MPI) \citep{Jin2024}. 
The \texttt{Nii-C} code was developed to address two difficulties commonly faced when sampling high-dimensional posterior distributions in orbital fitting for exoplanets: exploring multiple modes in a high-dimensional parameter space, and setting a good combination of proposal widths for all model parameters to achieve a favorable acceptance rate. 
These two issues are addressed by two complementary techniques: (1) Parallel tempering MCMC \citep{Geyer1995,Gregory2005}. This method runs multiple MCMC chains in parallel, each sampling either the original target posterior or a tempered version of it. Each parallel chain is governed by a parameter $\beta$, where $\beta = 1$ corresponds to the cold chain that samples the original posterior distribution, while $0 < \beta < 1$ yields a hotter chain that samples a posterior with a flattened likelihood.
By allowing the cold chain to swap states with the hotter chains according to a probability criterion \citep{Gregory2005,Jin2022}, parallel tempering enables the sampler to escape local optima more easily and thereby accelerates the global exploration of the parameter space. (2) An automated control system that tunes the proposal widths \citep{Jin2024}. Specifically, the \texttt{Nii-C} MCMC process is divided into an initial tuning stage and a subsequent posterior sampling stage. 
During the tuning stage, parallel tempering facilitates the exploration of the parameter space, while the Gaussian proposal widths can be tuned automatically to maintain a favorable acceptance rate and hence an efficient exploration of the parameter space. The length of the tuning stage (the number of MCMC iterations) can be specified in the "input.ini" file. At the end of the prescribed tuning stage, the sampler stops tuning the proposal widths and switches to standard parallel-tempering MCMC; the retained samples from the cold chain are then used for posterior parameter inference.
Such a combination of MCMC strategies facilitates convergence in planetary orbit fitting. Furthermore, \texttt{Nii-C} gains additional speed from its implementation in the C programming language.

\subsection{Keplerian Orbit Parameterization and Multi-Companion Superposition}
Considering a planetary system consisting of a host star and several companions, for the $k$th companion, the basic Keplerian parameters are
\begin{equation}
    \boldsymbol{\theta}_k =
(P_k,e_k,\omega_k,i_k,\Omega_k,q_k,\tau_k),
\end{equation}
where $P_k$ is the orbital period, $e_k$ is the eccentricity, $\omega_k$ is the argument of periastron, $i_k$ is the inclination, and $\Omega_k$ is the longitude of the ascending node.  The scale parameter $q_k$ depends on the data combination: it may be the RV semi-amplitude $K_k$, the companion mass $M_{p,k}$, or a directly sampled astrometric angular semi-major axis. The phase parameter $\tau_k$ is defined such that the mean anomaly at the reference epoch is $M_k(t_{\rm ref})=2\pi\tau_k$. Equivalently, $\tau_k$ sets the orbital phase at $t_{\rm ref}$:
$\tau_k=0$ is periastron, and $\tau_k=0.5$ is half an orbit after periastron.
Hereafter, the subscript $k$ denotes the companion index. 

In multi-companion systems, we adopt independent astrocentric Keplerian orbits rather than Jacobi coordinates. 
Each companion is treated as a separate two-body system with the host star, and the resulting stellar reflex signals are added linearly.
The subscript $k$ is omitted in the following equations when no ambiguity arises.

With this parameterization, the mean anomaly at time $t$ is
\begin{equation}
    M(t)
    =
    2\pi
    \left[
    \frac{t-t_{\rm ref}}{P}
    +\tau
    \right].
    \label{eq:mean_anomaly_tau}
\end{equation}
In the numerical implementation, $M(t)$ is wrapped into the interval
$[0,2\pi)$ before solving Kepler's equation.
The eccentric anomaly $E$ is obtained from Kepler's equation,
\begin{equation}
    M(t) = E(t)-e\sin E(t),
    \label{eq:kepler_equation}
\end{equation}
and the standard elliptical coordinates are
\begin{equation}
    X(t)=\cos E(t)-e,
    \qquad
    Y(t)=\sqrt{1-e^2}\sin E(t).
    \label{eq:XY}
\end{equation}
The pair $(X,Y)$ defines the orbital-plane coordinates of each companion at time $t$ and serves as the common Keplerian input to the branch-specific projection equations below.

\subsection{Sky-plane Projection and Mass Scaling}
We use the Thiele--Innes elements to project the Keplerian orbit onto the local tangent plane \citep{Thiele1883,Binnendijk1960,Heintz1978}. The adopted coordinate convention is
\begin{equation}
    \Delta\alpha^\ast \equiv \Delta\alpha\cos\delta,
\end{equation}
with positive $\Delta\alpha^\ast$ toward the east and positive $\Delta\delta$ toward the north. The line-of-sight coordinate is positive away from the observer, consistent with the RV convention. The inclination $i\in[0,\pi]$ describes a face-on orbit at $i=0$ or $\pi$ and an edge-on orbit at $i=\pi/2$. The apparent orbital motion is counterclockwise for $i<\pi/2$ and clockwise for $i>\pi/2$, with north up and east to the left. The longitude of the ascending node $\Omega$ is measured eastward from north, where the companion crosses the sky plane moving away from the observer. The argument of periastron $\omega_{\rm rel}$ is measured in the orbital plane from the ascending node to periastron in the direction of motion.
Then for a generic angular orbital scale $\rho$, the Thiele--Innes elements are written as
\begin{equation}
    \begin{aligned}
    A &= \rho\,(\cos\omega\cos\Omega
        -\sin\omega\sin\Omega\cos i) \\
    B &= \rho\,(\cos\omega\sin\Omega
        +\sin\omega\cos\Omega\cos i) \\
    F &= \rho\,(-\sin\omega\cos\Omega
        -\cos\omega\sin\Omega\cos i) \\
    G &= \rho\,(-\sin\omega\sin\Omega
        +\cos\omega\cos\Omega\cos i).
\end{aligned}
\end{equation}

For the IMG branch, the angular semi-major axis and argument of periastron are $\rho_{\rm rel}$ and $\omega_{\rm rel}$ of the companion-relative orbit. The AST and AL branches use the stellar-reflex angular scale $\rho_\star$, and the AST, AL, and RV branches use the stellar-reflex argument of periastron $\omega_\star$. The stellar-reflex and companion-relative positions are related by
\begin{equation}
    \boldsymbol{r}_{\star}
    = -\frac{M_{p}}{M_\star+M_{p}}
      \boldsymbol{r}_{{\rm rel}},
    \label{eq:reflex_vector}
\end{equation}

where $\boldsymbol{r}_{\rm rel}$ is the companion
position relative to the host star,
$\boldsymbol{r}_\star$ is the stellar reflex
position relative to the corresponding two-body
barycenter, $M_p$ is the companion mass, and
$M_\star$ is the host-star mass.

Equivalently, the same reflex orbit can be described by using
\begin{equation}
    \omega_{\star}=\omega_{\rm rel}+\pi .
    \label{eq:omega_shift}
\end{equation}
The same $\tau$ is used in both descriptions.

When the companion mass is sampled directly, the relative semi-major axis follows from Kepler's third law,
\begin{equation}
    a_{\rm rel}
    =\left[\frac{G(M_\star+M_{p})P^2}{4\pi^2}\right]^{1/3}.
    \label{eq:arel}
\end{equation}
The corresponding linear semi-major axis of the stellar reflex orbit is
\begin{equation}
    a_\star
    =\frac{M_p}{M_\star+M_p}a_{\rm rel}.
    \label{eq:a_star_from_mass}
\end{equation}
For $a_{\rm rel}$ and $a_\star$ in au and parallax $\varpi$ in mas, the companion-relative angular semi-major axis is
\begin{equation}
    \rho_{\rm rel}=a_{\rm rel}\,\varpi,
\end{equation}
and the stellar reflex angular semi-major axis is
\begin{equation}
    \rho_{\star}
    =a_\star\varpi
    =\frac{M_{p}}{M_\star+M_{p}}\rho_{\rm rel}.
    \label{eq:theta_star_mass}
\end{equation}

The AST and AL models neglect the flux contribution
of the companions. For an unresolved two-body system,
the photocentric orbit has an angular semi-major axis
$\rho_{\rm phot}=|B-\beta|\rho_{\rm rel}$, where
$B=M_p/(M_\star+M_p)$ and
$\beta=F_p/(F_\star+F_p)$ are the companion's mass and
flux fractions, respectively \citep{Chevalier2023}.
The fluxes are defined in the astrometric passband.
For $\beta\ll B$, the photocentric orbit approaches
the stellar reflex orbit. The approximation is justified
when the omitted displacement is negligible at the
precision of the observations.

When the RV semi-amplitude $K$ is sampled, the same linear reflex semi-major
axis can be inferred from
\begin{equation}
    a_{\star}
    =\frac{KP\sqrt{1-e^2}}{2\pi\sin i},
    \label{eq:a_star_from_K}
\end{equation}
with consistent units for $K$ and $P$. 

Thus the coordinates that enter the sky-plane astrometric branches are
obtained from Equation~(\ref{eq:XY}), with the orbital phase set by
$\tau$ at the reference epoch. With the coordinate convention adopted above, the projected offsets are
\begin{equation}\label{eq:sky_plane_offsets}
\begin{aligned}
    \Delta\alpha^\ast(t)&=B X(t)+G Y(t) \\
    \Delta\delta(t)&=A X(t)+F Y(t).
\end{aligned}
\end{equation}

\subsection{Forward Model for Direct Imaging}

We assume that all input detections are confirmed companions. The number of detections may vary between epochs. 
Their associations with individual modeled companions may either be specified by the user or treated as unknown.

For detection $j$ at epoch $e$, the observed relative position is
 
\begin{equation}
    \boldsymbol{y}_{{\rm IMG},e,j}
    = (\Delta\alpha^\ast_{e,j},\Delta\delta_{e,j}).
\end{equation}
 
The predicted position of companion $k$ is
 
\begin{equation}
    \boldsymbol{m}_{{\rm IMG},k}(t_{e,j})
    = (\Delta\alpha^\ast_{{\rm rel},k}(t_{e,j}),
       \Delta\delta_{{\rm rel},k}(t_{e,j})),
\end{equation}
 
computed from the companion-relative orbit.
For detection $j$ assigned to companion $k$, we define the residual vector as
\begin{equation}
    \boldsymbol{r}_{e,j,k}
    = \boldsymbol{y}_{{\rm IMG},e,j}
    - \boldsymbol{m}_{{\rm IMG},k}(t_{e,j}).
\end{equation}
The covariance matrix is
\begin{equation}
    \boldsymbol{C}_{e,j} =
    \begin{pmatrix}
    \sigma_{\alpha,e,j}^{2} &
    \rho_{e,j}\sigma_{\alpha,e,j}\sigma_{\delta,e,j}\\
    \rho_{e,j}\sigma_{\alpha,e,j}\sigma_{\delta,e,j} &
    \sigma_{\delta,e,j}^{2}
    \end{pmatrix},
\end{equation}
where $\rho_{e,j}$ is the correlation coefficient between the two coordinates. The corresponding Gaussian log-likelihood is
\begin{equation}
\begin{aligned}
    \ln\mathcal{L}_{{\rm IMG},e,j,k}
    =-\frac{1}{2}\Big[
    &\boldsymbol{r}_{e,j,k}^{T}
    \boldsymbol{C}_{e,j}^{-1}
    \boldsymbol{r}_{e,j,k}\\
    &+\ln\det\boldsymbol{C}_{e,j}
    +2\ln(2\pi)
    \Big].
    \label{eq:img_likelihood_label}
\end{aligned}
\end{equation}
Setting $\rho_{e,j}=0$ recovers the independent-coordinate likelihood.

For an epoch with $M_e$ detections and $N_p$
modeled companions ($M_e\leq N_p$), we consider all
assignments in which distinct detections correspond
to distinct companions. If all associations are unknown, the number of such assignments is
 
\begin{equation}
    C_e=\frac{N_p!}{(N_p-M_e)!}.
\end{equation}
 
Assuming equal prior probabilities for the
assignments and independent errors between detections,
we marginalize over the unknown association
(cf.\ \citealp{Lombardi2024}):
 
\begin{equation}
    \mathcal{L}_{{\rm IMG},e}
    =\frac{1}{C_e}
    \sum_{a\in\mathcal{A}_e}
    \prod_{j=1}^{M_e}
    \mathcal{L}_{{\rm IMG},e,j,a(j)},
    \label{eq:img_assignment_likelihood}
\end{equation}
 
Here $\mathcal{A}_e$ denotes the set of valid assignments, and $a(j)$ denotes the companion assigned to detection $j$.
When companion identities are provided, only assignments consistent with those identities are retained, and $C_e$ denotes the number of admissible assignments.
The normalization factor $1/C_e$ is independent of the orbital parameters and is omitted in the implementation.
Assignments with large positional residuals contribute negligibly to the likelihood.

\subsection{Forward Model for Radial Velocities}

For RV observation $i$ at time $t_i$ and data-set index $j(i)$, the multi-companion RV model is
\begin{equation}
    v_{\rm model}(t_i)=\sum_{k}
    K_k\left[\cos\left(\nu_k(t_i)+\omega_{\star,k}\right)
    +e_k\cos\omega_{\star,k}\right]+\gamma_{j(i)} ,
    \label{eq:rv_model}
\end{equation}
where $\nu_k$ is the true anomaly and $\gamma_{j(i)}$ is the velocity zero point of the corresponding data set. 

Each RV data set has a separate velocity zero point and jitter. With RV uncertainty $\sigma_{v,i}$ and RV jitter $\sigma_{{\rm jit,RV},j(i)}$, the effective variance is
\begin{equation}
    s_{{\rm RV},i}^2=\sigma_{v,i}^2+\sigma_{{\rm jit,RV},j(i)}^2 .
\end{equation}
The RV log-likelihood is
\begin{equation}
    \ln\mathcal{L}_{\rm RV}
    =-\frac{1}{2}\sum_i
    \left[
    \frac{(v_i-v_{\rm model}(t_i))^2}{s_{{\rm RV},i}^2}
    +\ln(2\pi s_{{\rm RV},i}^2)
    \right].
    \label{eq:rv_likelihood}
\end{equation}

\subsection{Forward Model for Two-dimensional Tangent-plane Astrometry}\label{subsect:AST}

The two-dimensional AST branch models the apparent motion of the host star in the local tangent plane. The observational data are
\begin{equation}
    \boldsymbol{y}_{{\rm AST},i}
    = (\Delta\alpha^\ast_i,\Delta\delta_i),
\end{equation}
relative to the reference position stored with the input data. To first order in local tangent-plane offsets, the model is the sum of the five-parameter single-star motion and the Keplerian stellar reflex motion:
\begin{equation}
\begin{aligned}
    \Delta\alpha^\ast_{\rm model}(t_i) &=
    \Delta\alpha^\ast_0
    +\mu_{\alpha^\ast}\Delta t_i
    +\varpi f_{\alpha^\ast}(t_i)
    +\sum_{k}\Delta\alpha^\ast_{\star,k}(t_i) \\
    \Delta\delta_{\rm model}(t_i) &=
    \Delta\delta_0
    +\mu_\delta\Delta t_i
    +\varpi f_\delta(t_i)
    +\sum_{k}\Delta\delta_{\star,k}(t_i).
    \label{eq:ast_model_simple}
\end{aligned}
\end{equation}
Here $\Delta t_i=t_i-t_{\rm ref}$ is the time in Julian years relative to the astrometric reference epoch. The constants $\Delta\alpha^\ast_0$ and $\Delta\delta_0$ are the fitted position offsets of the host star at $t_{\rm ref}$ with respect to the adopted reference position. The terms $\mu_{\alpha^\ast}$ and $\mu_\delta$ are the proper-motion components in the east--west and north--south tangent-plane directions, respectively. The parallax $\varpi$ is multiplied by the dimensionless parallax factors $f_{\alpha^\ast}(t_i)$ and $f_\delta(t_i)$, which describe the apparent displacement caused by the barycentric position of the observer projected onto the two tangent-plane axes.

The final terms in Eq.~(\ref{eq:ast_model_simple}) are the orbital contributions. For the $k$th companion, $\Delta\alpha^\ast_{\star,k}(t_i)$ and $\Delta\delta_{\star,k}(t_i)$ are the sky-plane coordinates of the stellar reflex orbit, computed from the Keplerian elements and the stellar-reflex angular scale. The numerical AST model propagates the reference position and proper motion using SOFA (Standards of Fundamental Astronomy), includes observer-dependent parallax, and optionally applies aberration.

For each AST epoch, we define the residual
vector and covariance matrix as
 
\begin{equation}
    \boldsymbol{r}_i=
    \begin{pmatrix}
    \Delta\alpha^\ast_i-
    \Delta\alpha^\ast_{{\rm model},i}\\
    \Delta\delta_i-\Delta\delta_{{\rm model},i}
    \end{pmatrix},
\end{equation}
\begin{equation}
    \boldsymbol{C}_i=
    \begin{pmatrix}
    \sigma_{\alpha,i}^2 & c_{\alpha\delta,i}\\
    c_{\alpha\delta,i} & \sigma_{\delta,i}^2
    \end{pmatrix},
\end{equation}
 
where $c_{\alpha\delta,i}$ is the covariance
between the two coordinates, expressed in the same angular units squared as the variances. Assuming independent
measurement errors between epochs, the AST
log-likelihood is
 
\begin{equation}
\begin{aligned}
    \ln\mathcal{L}_{\rm AST}
    =-\frac{1}{2}\sum_i\Big[
    &\boldsymbol{r}_i^T\boldsymbol{C}_i^{-1}
    \boldsymbol{r}_i\\
    &+\ln\det\boldsymbol{C}_i+2\ln(2\pi)
    \Big].
\end{aligned}
    \label{eq:ast_likelihood}
\end{equation}
 
The covariance matrices must be positive
definite. Setting $c_{\alpha\delta,i}=0$ recovers
the diagonal likelihood. Correlations between
different observing epochs are not modeled.

In the AST+RV module, the astrometric scale is derived from the sampled RV semi-amplitude through Eq.~(\ref{eq:a_star_from_K}). In the IMG+AST module, the scale is derived from the companion mass, stellar mass, orbital period, and parallax through Eqs.~(\ref{eq:arel})--(\ref{eq:theta_star_mass}). In both cases, the five single-star astrometric parameters are sampled jointly with the nonlinear orbital parameters.

\subsection{Forward Model for One-dimensional Along-scan Astrometry}

Gaia epoch astrometry can be expressed in local plane coordinates (LPCs) relative to a source-specific reference position \citep{LindegrenBastian2022}.
The along-scan and across-scan coordinates are obtained by rotating the local celestial coordinates into the scan frame. 
This representation was used in the published epoch astrometry of Gaia BH3 \citep{GaiaPanuzzo2024BH3} and is adopted in the Gaia DR4 epoch astrometry products \citep{Hernandez2026DR4}.
We denote the AL local plane coordinate ($w_i$ in the Gaia convention) by $\eta_i\equiv w_i\equiv {\rm AL}_i$, in mas. For scan angle $\psi_i$ and along-scan parallax factor $f_{{\rm AL},i}$, the model is \citep{LindegrenBastian2022,Feng2023GOST}
\begin{equation}
\begin{aligned}
    \eta_{{\rm model},i} =
    &\left[\Delta\alpha^\ast_0
    +\mu_{\alpha^\ast}\Delta t_i
    +\sum_{k}\Delta\alpha^\ast_{\star,k}(t_i)
    \right]\sin\psi_i \\
    &+\left[\Delta\delta_0
    +\mu_\delta\Delta t_i
    +\sum_{k}\Delta\delta_{\star,k}(t_i)
    \right]\cos\psi_i
    +\varpi f_{{\rm AL},i},
    \label{eq:al_model}
\end{aligned}
\end{equation}
where $\Delta t_i=t_i-t_{\rm ref}$ is expressed in Julian years. The scan angle $\psi$ follows the Gaia/GOST convention and is measured as the position angle of the along-scan direction, with $\psi=0$ toward local north
and $\psi=90^\circ$ toward local east. Equivalently, the planetary AL contribution is
\begin{equation}
    {\rm AL}_{{\rm orb},i}
    =\sum_{k}\Delta\alpha^\ast_{\star,k}(t_i)\sin\psi_i
    +\sum_{k}\Delta\delta_{\star,k}(t_i)\cos\psi_i .
    \label{eq:al_orb}
\end{equation}
The input AL coordinates must refer to a consistent local reference position; the model describes the AL coordinates themselves rather than residuals from a five-parameter solution.
The epoch astrometry products in Gaia DR4 provide the principal observables required by this model, namely the AL centroid coordinates, observation times, scan angles, parallax factors, and associated uncertainties \citep{Hernandez2026DR4}.

With formal AL uncertainty $\sigma_{w,i}$ and jitter $\sigma_{{\rm jit,AL}}$, the effective variance is
\begin{equation}
    s_{{\rm AL},i}^2=\sigma_{w,i}^2+\sigma_{{\rm jit,AL}}^2 .
\end{equation}
Conditional on the single-star astrometric parameters and assuming independent errors between epochs, the AL log-likelihood is
\begin{equation}
    \ln\mathcal{L}_{\rm AL}
    =-\frac{1}{2}\sum_i
    \left[
    \frac{(\eta_i-\eta_{{\rm model},i})^2}{s_{{\rm AL},i}^2}
    +\ln(2\pi s_{{\rm AL},i}^2)
    \right].
    \label{eq:al_likelihood}
\end{equation}

{For applications to Gaia DR4 epoch astrometry, GLEAM also provides a Python script for preprocessing Gaia DR4 epoch astrometry following \citet[Section~2.2]{Sahlmann2026DR4} and Section~11.1.3 of the Gaia DR4 documentation%
\footnote{\url{https://gea.esac.esa.int/archive/documentation/GDR4/Data_analysis/chap_cu4nss/sec_cu4nss_intro/ssec_cu4nss_intro_preprocessing.html}}.
By default, only AF1--AF9 measurements are used. Blended transits, calibration faint-star observations, invalid measurements, and observations before 2014 November 29 are excluded.
The accepted CCD processing flags are 0 and 8192, with additional flags of 9024 and 9040 for AF1 and 832 for AF2--AF9 at gate 4.
Within each transit, measurements deviating from the median by more than $3\sigma_{\rm MAD}$ are rejected. At least five valid CCD measurements are required before and after clipping.
Both transits in pairs separated by less than 100.5 minutes are discarded. The remaining CCD measurements are combined by inverse-variance weighting.
For sources with $\varpi > 5$~mas, the AL coordinates are corrected for perspective acceleration using the parallax, proper motion, and radial velocity.
Barycentrically corrected epochs are converted from TCB to TDB.}

\subsection{Analytical Marginalization in the AL Branch}

At fixed sampled parameters $\boldsymbol{\phi}$,
the AL model is linear in the single-star astrometric
parameters. In AL-only fits, the angular semi-major
axis of the stellar reflex orbit is sampled directly,
allowing all five astrometric parameters to be
marginalized analytically. We define
 
\begin{equation}
    \boldsymbol{x}=
    (\Delta\alpha^\ast_0,\Delta\delta_0,
    \mu_{\alpha^\ast},\mu_\delta,\varpi)^T,
\end{equation}
\begin{equation}
    y'_i=\eta_i-{\rm AL}_{{\rm orb},i},
\end{equation}
 
so that
 
\begin{equation}
    \boldsymbol{y}'=\boldsymbol{H}\boldsymbol{x}
    +\boldsymbol{\epsilon},
\end{equation}
 
with design rows
 
\begin{equation}
    \boldsymbol{H}_i=
    (\sin\psi_i,\cos\psi_i,
    \Delta t_i\sin\psi_i,
    \Delta t_i\cos\psi_i,f_{{\rm AL},i}).
\end{equation}
 
For AL+IMG and AL+RV fits, the parallax is
sampled because it enters the orbital scale.
Only the four position and proper-motion parameters
are marginalized. In these cases, the parallax
contribution $\varpi f_{{\rm AL},i}$ is also subtracted
from $y'_i$, and the last column of $\boldsymbol{H}$
is omitted.

Let $\boldsymbol{V}=\mathrm{diag}(s_{{\rm AL},i}^2)$
be the AL covariance matrix and
$\boldsymbol{W}=\boldsymbol{V}^{-1}$.
The conditional least-squares solution is
 
\begin{equation}
    \widehat{\boldsymbol{x}}
    =\boldsymbol{A}^{-1}
    \boldsymbol{H}^{T}\boldsymbol{W}\boldsymbol{y}',
    \qquad
    \boldsymbol{A}=\boldsymbol{H}^{T}
    \boldsymbol{W}\boldsymbol{H},
    \label{eq:profile5p}
\end{equation}
 
assuming a full-rank design matrix. Completing the square gives
 
\begin{equation}
\chi^2(\boldsymbol{x})=\chi^2(\widehat{\boldsymbol{x}})
+(\boldsymbol{x}-\widehat{\boldsymbol{x}})^T
\boldsymbol{A}(\boldsymbol{x}-\widehat{\boldsymbol{x}}).
\end{equation}
 
Following the Gaussian marginalization approach
used in orbit fitting \citep{Brandt2021}, we integrate
over the $k$ linear parameters under a constant
flat prior measure on $\mathbb{R}^k$:
 
\begin{equation}
    \mathcal{L}_{\rm AL,marg}(\boldsymbol{\phi})
    \propto
    \int_{\mathbb{R}^k}
    \mathcal{L}_{\rm AL}(\boldsymbol{\phi},
    \boldsymbol{x})\,{\rm d}^{k}\boldsymbol{x},
\end{equation}
\begin{equation}
\begin{aligned}
    \ln\mathcal{L}_{\rm AL,marg}
    =&\ \ln\mathcal{L}_{\rm AL}
    (\boldsymbol{\phi},\widehat{\boldsymbol{x}})\\
    &+\frac{1}{2}
    \left[k\ln(2\pi)-\ln\det\boldsymbol{A}\right],
\end{aligned}
    \label{eq:al_marginal_likelihood}
\end{equation}
 
up to a parameter-independent constant,
where $k=5$ for AL-only fits and $k=4$ for joint fits.
The determinant term is retained because
$\boldsymbol{W}$ depends on the AL jitter.
The linear system and its log determinant are
evaluated by Cholesky decomposition. The flat prior
is improper (including the parallax in AL-only fits); the resulting likelihood is used for
parameter inference rather than evidence calculations.

The posterior uncertainties of the linear
parameters are recovered by drawing from the
conditional distribution
 
\begin{equation}
    \boldsymbol{x}\mid\boldsymbol{\phi},D_{\rm AL}
    \sim\mathcal{N}
    \left(\widehat{\boldsymbol{x}},
    \boldsymbol{A}^{-1}\right)
    \label{eq:al_conditional_posterior}
\end{equation}
 
at retained cold-chain states. Combining these
draws accounts for both the conditional uncertainty
of the linear parameters and the uncertainty in
the sampled parameters.

\subsection{Bayesian inference}
The posterior distribution is expressed as
\begin{equation}
    p(\boldsymbol{\theta}\mid D) \propto
    \mathcal{L}(D\mid\boldsymbol{\theta})\,\pi(\boldsymbol{\theta}),
\end{equation}
where $D$ denotes the available observational data, $\boldsymbol{\theta}$ is the model parameter vector and $\pi(\boldsymbol{\theta})$ represents the prior distribution.  Assuming conditional independence between data branches at fixed sampled parameters, the total log-likelihood is
\begin{equation}
    \ln \mathcal{L}=
    \ln \mathcal{L}_{\rm RV}
    +\ln \mathcal{L}_{\rm IMG}
    +\ln \mathcal{L}_{\rm AST}
    +\ln \mathcal{L}_{\rm AL},
    \label{eq:total_likelihood}
\end{equation}
with absent data branches omitted. For AL-based fits, the marginalized likelihood
in Eq.~(\ref{eq:al_marginal_likelihood}) is used. This additive structure makes the same implementation usable for single-observable fits and for joint fits such as AST+RV, IMG+AST, AL+IMG, and AL+RV.  Similar multi-method Keplerian formulations are widely used in RV, direct-imaging, and astrometric orbit fitting \citep[e.g.,][]{Wright2009,Blunt2020,Brandt2021,Thompson2023}.
For explicitly sampled parameters, prior distributions and parameter bounds are user-defined. \texttt{GLEAM} provides uniform and truncated Gaussian priors on $P$, and uniform and Beta priors on $e$ \citep[e.g.,][]{Kipping:2013:MNRAS}.
Bounded uniform priors can be adopted when no specific prior information is available, while informative priors may be used when justified by independent observations or prior knowledge of the system \citep{Barragan2019Pyaneti}.
The choice of prior is particularly important for poorly constrained orbits.

\section{Gaia-like Astrometric Data Simulation}\label{sec:simulation}

We generate Gaia-like astrometric data for controlled tests, using available scanning geometry, published performance prescriptions, and adopted stellar and orbital parameters.
Although Gaia DR4 now provides epoch astrometry, simulated observations remain useful for controlled validation because the injected orbital parameters are known \citep{Yahalomi2026Epochalypse}. 
The two simulated representations are two-dimensional tangent-plane astrometry in $\Delta\alpha^\ast,\Delta\delta$ and one-dimensional AL astrometry following Eq.~(\ref{eq:al_model}).

\subsection{Scanning Geometry}

The scanning geometry is taken from the Gaia
Observation Forecast Tool (GOST)
\footnote{\url{https://gaia.esac.esa.int/gost/}}.
For each target, the predicted focal-plane crossings are queried through the GOST web interface using the source name or coordinates and a specified time interval, with the default scanning-law settings.
The results are downloaded as CSV files. The AST simulator uses the barycentric observation times, while the AL simulator additionally uses the scan angles and along-scan parallax factors.
All predicted epochs are retained without additional filtering for operational data gaps.
The resulting Gaia-like data are intended for method validation rather than reproducing the actual Gaia observing cadence.

\subsection{Simulation of One-dimensional Along-scan Astrometry}

For each simulated epoch, the inputs are the observation time ($\mathrm{JD}_{\rm TCB}$), Gaia scan angle, and along-scan parallax factor.

The noiseless AL observable is therefore obtained by evaluating
Eq.~(\ref{eq:al_model}) at the simulated epoch.  The final simulated datum is
then generated as
\begin{equation}
\begin{aligned}
    \eta_{\rm AL,sim}(t_i)&
    =
    \eta_{\rm AL,0}(t_i)
    +
    \epsilon_i \\
    \epsilon_i &\sim \mathcal{N}\left(0,\sigma_{\rm AL}^2(G)\right),
\end{aligned}
\end{equation}
where $\eta_{\rm AL,0}$ is the noiseless model prediction and
$\sigma_{\rm AL}(G)$ is the adopted single-epoch along-scan uncertainty. 

We adopt the magnitude-dependent AL residual scatter represented by the blue curve in Fig.~A.1 of \citet{Lindegren2021} as the noise level in our simulated AL data.
Within the digitized magnitude range, $\sigma_{\rm AL}(G)$ is obtained by
interpolation.  For targets brighter than the bright end of the curve, the
uncertainty is fixed to the value at the brightest covered magnitude, rather
than extrapolated.  This avoids unsupported assumptions about very bright
sources and keeps the simulated bright-end errors conservative.

\subsection{Simulation of Two-dimensional Tangent-plane Astrometry}

The two-dimensional simulator evaluates the host-star apparent position using the single-star astrometric baseline and the stellar-reflex orbit described in Section~\ref{subsect:AST}. The same input representation can also describe multi-epoch tangent-plane astrometry from other facilities.

The apparent position also includes the parallax displacement from the observer barycentric position, and an optional first-order aberration term can be included when the corresponding observer velocity is provided.  These steps are intended to make the simulated tangent-plane data geometrically closer to Gaia-like apparent positions.  They do not represent a full reproduction of the Gaia relativistic observation model or the official astrometric calibration chain.

For the simulated AST data, we adopt the magnitude-dependent AL field-of-view precision of \citet{Perryman2014} for each tangent-plane coordinate, assuming independent Gaussian errors.
The fitting module also supports nonzero within-epoch covariances.

\subsection{Scope and Limitations of the Simulated Data}

The simulator should not be interpreted as a replacement for the Gaia processing pipeline.  Real Gaia epoch astrometry is affected by attitude reconstruction, calibration updates, gate and window configuration, source color, crowding, FoV-dependent systematics, CCD-level effects, correlated noise, and the detailed relativistic observation model \citep{Hernandez2026DR4}.  These effects are intentionally simplified or omitted here.  The resulting data are therefore best understood as transparent Gaia-like test cases for Gaia-oriented fitting experiments, not as official Gaia data products.
Both AST and AL simulations adopt the dark-companion approximation, neglecting photocentric shifts due to companion flux.

\section{Example Fits}\label{sec:examples}

This section presents a series of representative orbit fitting examples involving astrometric observables. The selected systems are intended to demonstrate different combinations of data types and orbital configurations. The two-dimensional AST and one-dimensional AL data used below are generated with the Gaia-like simulator described in Section~\ref{sec:simulation}, while direct-imaging and RV measurements are adopted from published observations. Table~\ref{tab:example_targets} summarizes the host-star properties of the example systems.

Bounded uniform priors are adopted for all explicitly sampled parameters in the example fits. The adopted period ranges are informed by previously identified periodicities, since these examples concern known systems rather than blind companion searches.
The choice of prior can be particularly important for poorly constrained orbits \citep{ONeil2019Priors}.
Uniform priors on $\cos i$ correspond to isotropic orbital orientations. The stellar masses are held fixed at the adopted values.

The example fits use eight parallel-tempering chains with $10^6$ iterations per chain and fixed inverse temperatures $\beta=\{0.005,0.015,0.04,0.10,0.25,0.50,0.78,1.0\}$.
The first 60\% of the saved cold-chain samples are discarded as burn-in during post-processing.

Sampling stability is assessed using bulk and tail effective sample sizes (ESS), rank-normalized split-$\widehat{R}$, trace plots, and the consistency of posterior quantiles across chain segments \citep{Vehtari2021,Jiao2026NiiMALA}.
For single-run fits, $\widehat{R}$ serves only as a within-chain diagnostic. These measures are interpreted in conjunction with the posterior structure.

\begin{deluxetable*}{lccccccccl}
\tabletypesize{\footnotesize}
\tablecaption{Host-star properties for the fitted cases.\label{tab:example_targets}}
\tablehead{
\colhead{Target} & \colhead{Alias} & \colhead{$\mu_{\alpha^\ast}$} & \colhead{$\mu_\delta$} & \colhead{Sp. type} & \colhead{$M_\star$} & \colhead{Distance} & \colhead{G-Mag.}  & \colhead{Ref.}  \\
\colhead{} & \colhead{} & \colhead{mas\,yr$^{-1}$} & \colhead{mas\,yr$^{-1}$} & \colhead{} & \colhead{($M_\odot$)} & \colhead{(pc)} & \colhead{} & \colhead{} 
}
\startdata
Gaia-4 & \nodata & -75.412 & 18.063 & K/early-M & $0.644\pm0.025$ & $73.483$ & $11.908$ & \citet{Kanodia2026Gaia4} \\
HD~164604 & Pincoya & -34.658 & -42.253 & K3.5~V & $0.77\pm0.02$ & $39.363$ & $9.332$ & \citet{Xiao2026HD164604} \\
HD~206893 & \nodata & 94.112 & -0.463 & F5~V & $1.32^{+0.07}_{-0.05}$ & $40.758$ & $6.586$ & \citet{Hinkley2023HD206893} \\
$\beta$~Pictoris & GJ~219 & 5.160 & 84.041 & A5--A6~V & $1.795\pm0.027$ & $19.744$ & $3.823$ & \citet{Stassun2019TIC} \\
GJ~3512 & \nodata & -260.276 & -1279.562 & M5.5~V & $0.123\pm0.009$ & $9.497$ & $13.082$ & \citet{Morales2025CARMENES}
\enddata
\tablecomments{
Except for the stellar masses, the listed 
parameters are taken from the Gaia DR3 catalogue queried through the Gaia
Archive \citep{GaiaCollaboration2023DR3Summary}.  The proper motions correspond to the Gaia DR3 reference epoch J2016.0, with
$\mu_{\alpha^\ast}\equiv \mu_\alpha\cos\delta$. The stellar masses are adopted
from the references listed in the last column.
}
\end{deluxetable*}

\subsection{Astrometric Examples}

\subsubsection{Two-dimensional AST-only: Gaia-4}

\begin{figure*}[t]
\centering
\IfFileExists{AST_gaia4.pdf}{\includegraphics[width=0.9\textwidth,
  height=0.70\textheight,
  keepaspectratio]{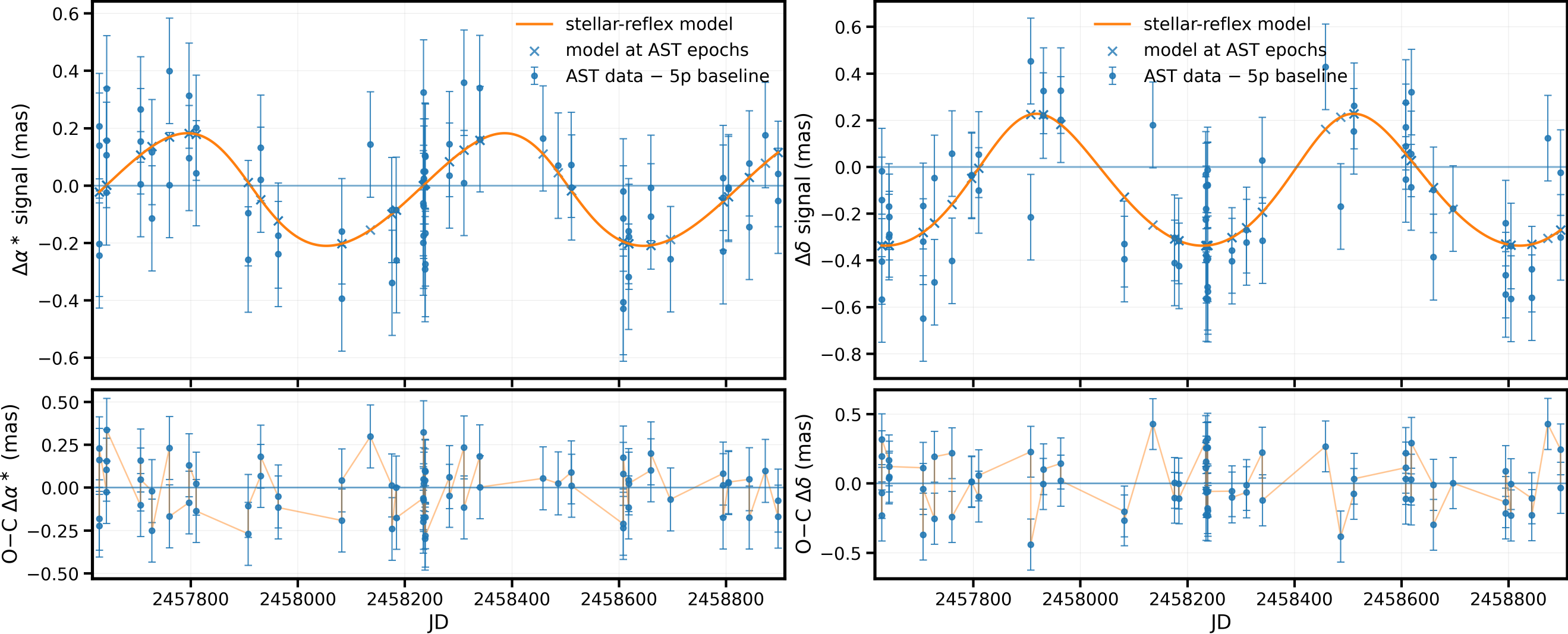}}{\fbox{\parbox{0.9\textwidth}{\centering AST\_gaia4.pdf}}}
\caption{
Gaia-4 AST-only single-planet fitting diagnostics. 
The upper panels show the isolated stellar-reflex signals in 
$\Delta\alpha^\ast$ and $\Delta\delta$ after subtracting the fitted 
five-parameter astrometric baseline (5p; the single-star astrometric motion). 
The solid curves are the best-fit reflex model, while the crosses show 
the model evaluated at the AST epochs. 
The lower panels show the O--C residuals relative to the full 
five-parameter plus single-planet model.
}
\label{fig:gaia4}
\end{figure*}

Gaia-4 is adopted as a representative AST-only single-companion system. The orbital solution of \citet{Kanodia2026Gaia4} is adopted to generate the two-dimensional AST data. The purpose of this example is to verify the AST branch by recovering a published orbital solution using only simulated two-dimensional tangent-plane astrometry. 
In this example, the fit used 76 observational data points in total.
The fitted parameters are compared with the reference solution in Table~\ref{tab:example_orbital_params}, and the corresponding astrometric diagnostics are shown in Figure~\ref{fig:gaia4}. 
The injected period, eccentricity, and companion mass lie within the respective 68\% posterior intervals.
The inclination is somewhat overestimated, and the argument of periastron remains poorly constrained at the adopted astrometric precision.

\subsubsection{AL-only Fitting and Improvement with RV: HD~164604}

\begin{figure}[htbp]
\centering
\IfFileExists{AL_HD164604.pdf}{\includegraphics[width=0.45\textwidth,
  height=0.70\textheight,
  keepaspectratio]{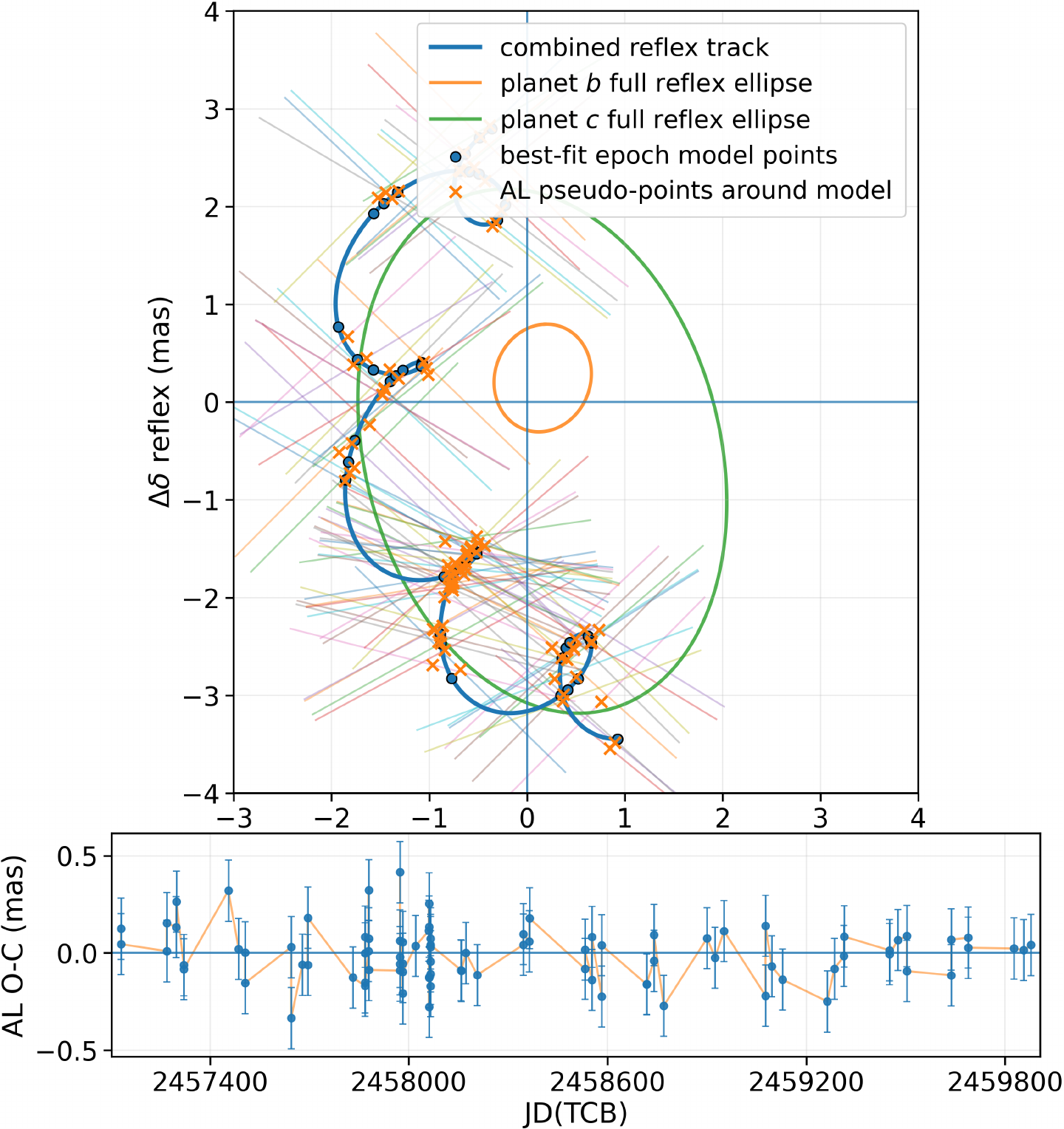}}{\fbox{\parbox{0.45\textwidth}{\centering AL\_HD164604.pdf}}}
\caption{HD~164604 Gaia-like AL-only fitting diagnostics. 
The upper panel shows the best-fit sky-plane stellar reflex orbit 
in $\Delta\alpha^\ast$ and $\Delta\delta$, including the combined two-planet 
track and the individual full reflex ellipses. 
Filled points show the best-fit reflex positions at the AL epochs. 
Crosses show where each one-dimensional AL measurement would lie in the sky plane 
when its residual is projected along the local scan direction.
The lower panel shows the AL O--C residuals relative to the combined astrometric and orbital model.
}
\label{fig:hd164604_al}
\end{figure}

HD~164604 is a nearby K-type star hosting two known companions with orbital solutions obtained from joint RV and astrometric analyses \citep{Xiao2026HD164604}.
We adopt the prograde solution from this study to generate the simulated AL data. We first fit the 90 simulated AL measurements without RV constraints.
The recovered orbital parameters are listed in Table~\ref{tab:example_orbital_params}, and the best-fit sky-plane orbit and AL residuals are shown in Figure~\ref{fig:hd164604_al}.

The recovered orbital periods and eccentricities are broadly consistent with the reference values, whereas the inclinations, particularly that of HD~164604~c, are less well recovered.
The simulated AL observations span 7.52~yr, covering only about half of the 14.75~yr orbital period of the outer companion \citep{Xiao2026HD164604}.
Part of the long-period orbital motion can therefore be absorbed into the stellar position and proper-motion terms \citep{Perryman2014}.
The nearly face-on orbital configurations further complicate the determination of inclination \citep{Makarov2025Inclination}.
In a separate least-squares test, fixing the stellar astrometric parameters at their injected values reduces the best-fit inclination of HD~164604~c from $45.1^\circ$ to $14.5^\circ$, illustrating this degeneracy.

We then fit the same simulated AL data together with 53 published RV measurements: 18 from MIKE \citep{Arriagada2010} and 35 from PFS \citep{Xiao2026HD164604}, spanning a total of approximately 21~yr. 
The joint fit is performed with the AL+RV module of \texttt{GLEAM}, using bounded uniform priors for all sampled parameters and independent RV offsets and jitter terms for the two instruments.

\begin{figure*}[htbp]
\centering
\includegraphics[width=0.95\textwidth,
keepaspectratio]{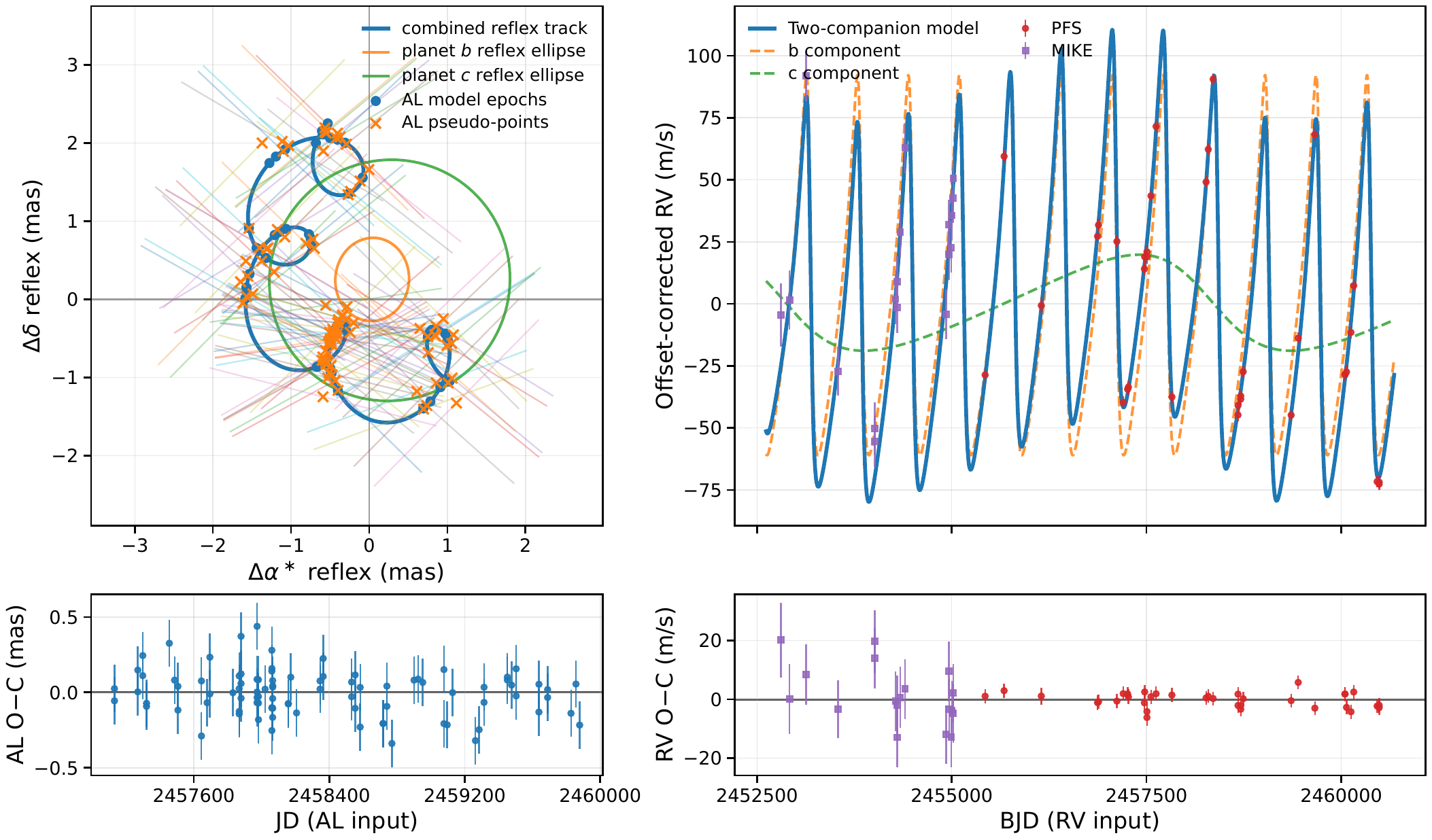}
\caption{Joint AL+RV fit for HD~164604.
The upper-left panel shows the best-fit sky-plane
stellar reflex orbit, and the upper-right panel
shows the RV model and the MIKE and PFS measurements
after subtraction of their respective velocity
offsets. The lower panels show the AL and RV
O--C residuals, respectively.}
\label{fig:hd164604_al_rv}
\end{figure*}

The joint fit provides tighter constraints on the orbital parameters, particularly the inclinations and arguments of periastron. 
The RV measurements constrain the projected orbital velocity, providing complementary information to the astrometric reflex motion.
The recovered inclinations of HD~164604~b and c are $10.80^{+0.67}_{-0.59}$~deg and $8.12^{+0.66}_{-0.58}$~deg, respectively, in agreement with the reference values. 
The results are listed in Table~\ref{tab:example_orbital_params}, and the best-fit models and residuals are shown in Figure~\ref{fig:hd164604_al_rv}.
This comparison suggests that caution is needed when interpreting AL-only orbital solutions for long-period companions with incomplete orbital coverage, even when the observed AL data are well reproduced.

\subsection{Astrometry and Direct Imaging}

\subsubsection{One-dimensional AL + IMG: HD~206893}

\begin{figure*}[t]
\centering
\IfFileExists{AL_IMG_HD206893.pdf}{\includegraphics[width=0.9\textwidth,
  height=0.70\textheight,
  keepaspectratio]{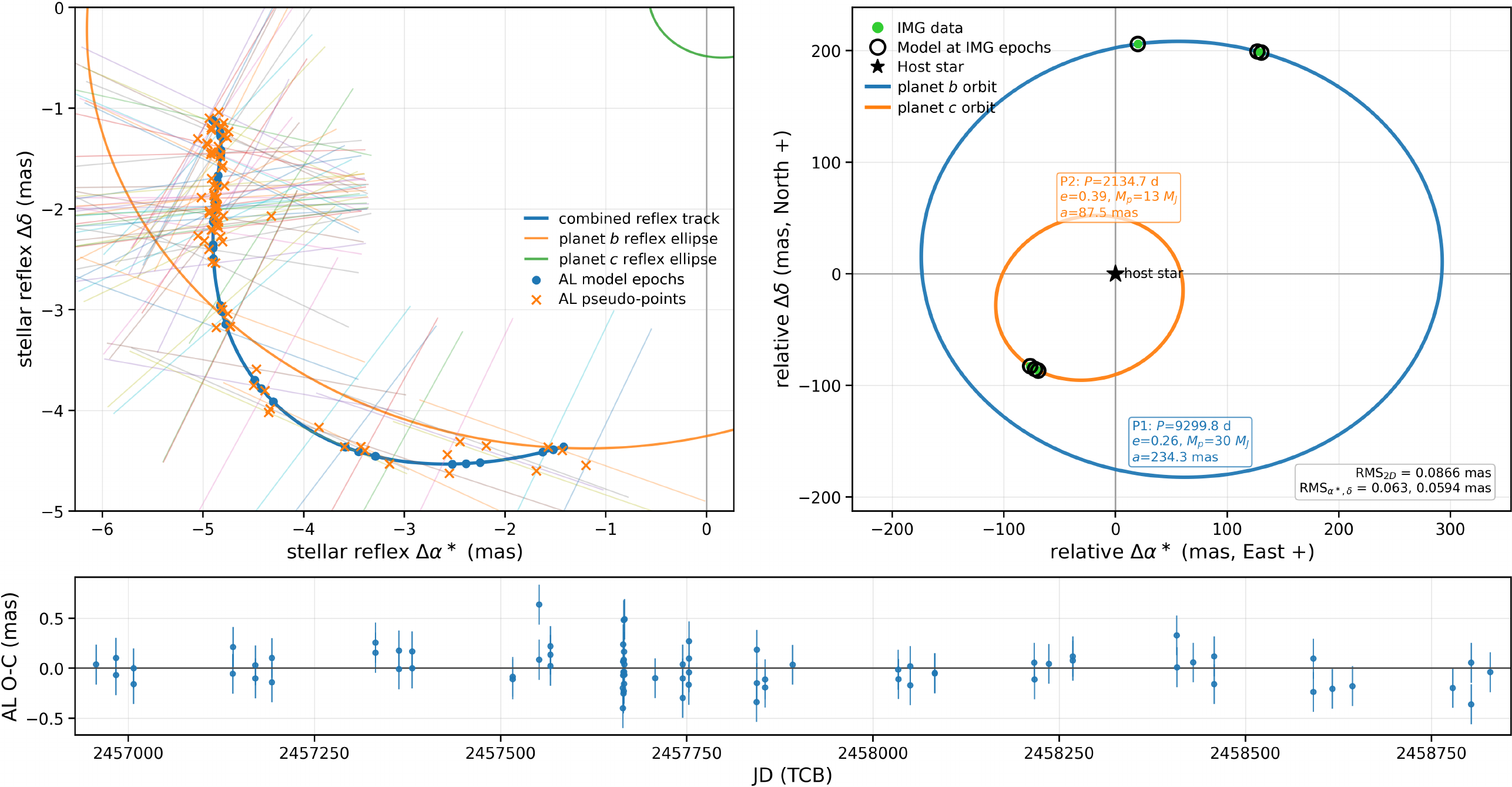}}{\fbox{\parbox{0.9\textwidth}{\centering AL\_IMG\_HD206893.pdf}}}
\caption{
HD~206893 AL+IMG joint-fitting diagnostics. 
The upper-left panel shows the AL-constrained sky-plane stellar-reflex orbit, 
including the combined two-planet track and the individual reflex ellipses. 
Filled points mark the best-fit reflex positions at the AL epochs, while crosses 
visualize the one-dimensional AL measurements projected onto the sky plane along 
the local scan direction. 
The upper-right panel shows the direct-imaging relative astrometry and the 
best-fit companion-relative orbits, with open circles marking the model 
positions at the IMG epochs. 
The bottom panel shows the AL O--C residuals
relative to the combined astrometric and orbital model.}

\label{fig:hd206893}
\end{figure*}

The HD~206893 example combines simulated AL astrometry with relative astrometry from direct imaging.  The orbital parameters used to generate the AL data are adopted from the direct-discovery analysis of HD~206893c by \citet{Hinkley2023HD206893}.  The IMG data are the relative astrometric measurements reported in the same work.  In this example, the fit used 85 observational data points in total. The fitted parameters are compared in Table~\ref{tab:example_orbital_params}, and the joint AL+IMG diagnostics are shown in Figure~\ref{fig:hd206893}.
The recovered orbital periods, masses, and orientations are broadly consistent with the reference solution, although the eccentricity of HD~206893~B is somewhat higher.
The limited orbital coverage of the outer companion and the use of different orbital parameterizations may contribute to this difference, as \citet{Hinkley2023HD206893} adopted Jacobi coordinates.
The published coordinate correlations of the GRAVITY measurements are included in the IMG likelihood.

\subsubsection[Two-dimensional AST + IMG: Beta Pictoris]{Two-dimensional AST + IMG: $\beta$~Pictoris}

\begin{figure}[htbp]
\centering
\IfFileExists{IMG_AST_GJ219_IMG.pdf}{\includegraphics[width=0.45\textwidth,
  height=0.70\textheight,
  keepaspectratio]{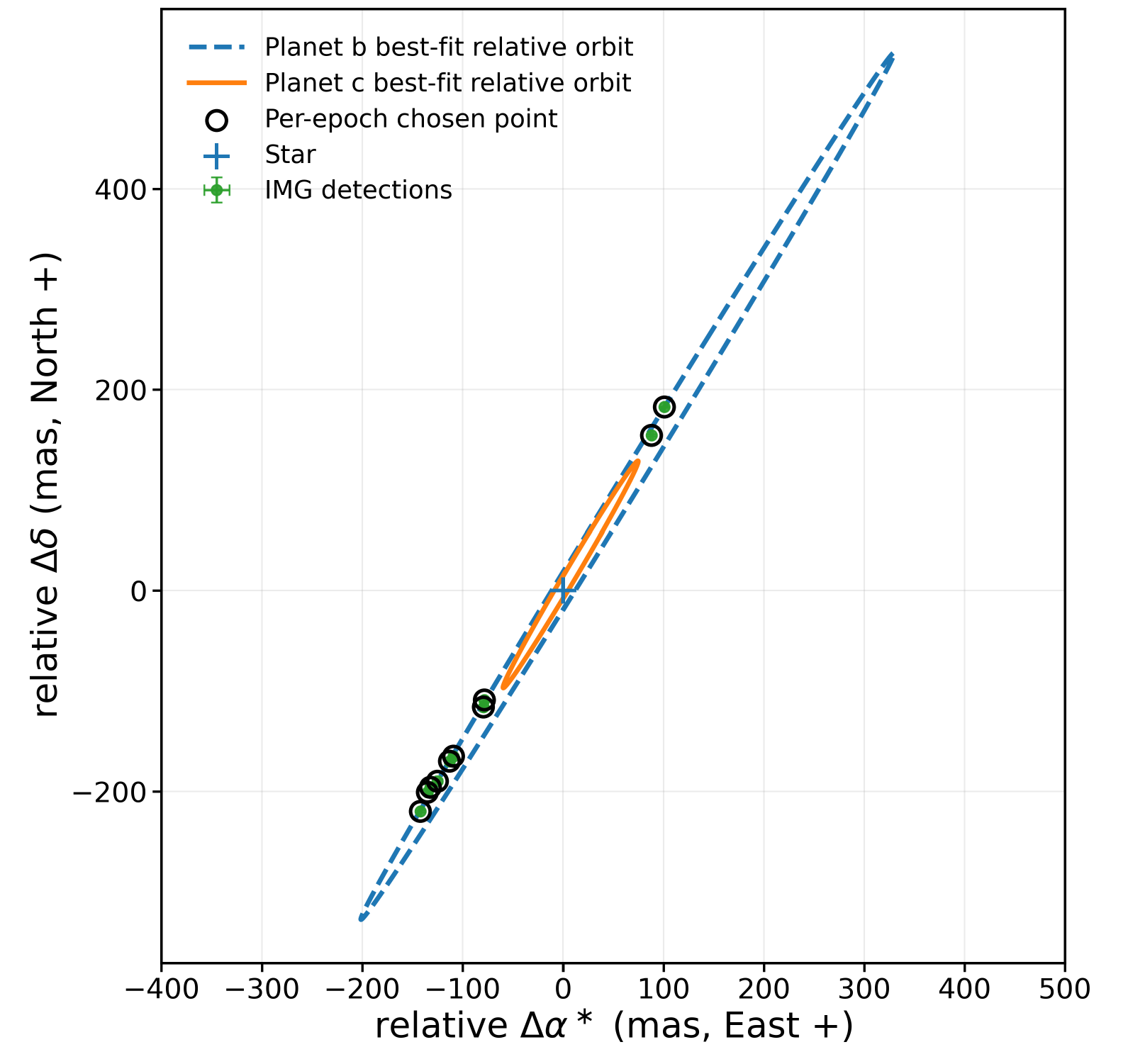}}{\fbox{\parbox{0.45\textwidth}{\centering IMG\_AST\_GJ219\_IMG.pdf}}}
\caption{$\beta$~Pictoris IMG relative-orbit diagnostics. 
The dashed and solid curves show the best-fit companion-relative orbits of 
planet~b and planet~c, respectively. 
Points with error bars are the IMG detections, while open circles mark the model positions at the IMG observing epochs, intended for comparison with the best-fit planetary orbits. The nearly edge-on orbits ($i\simeq90^\circ$) appear almost linear in the sky-plane projection.}
\label{fig:gj219_img}
\end{figure}

\begin{figure*}[t]
\centering
\IfFileExists{IMG_AST_GJ219_AST.pdf}{\includegraphics[width=0.9\textwidth,
  height=0.70\textheight,
  keepaspectratio]{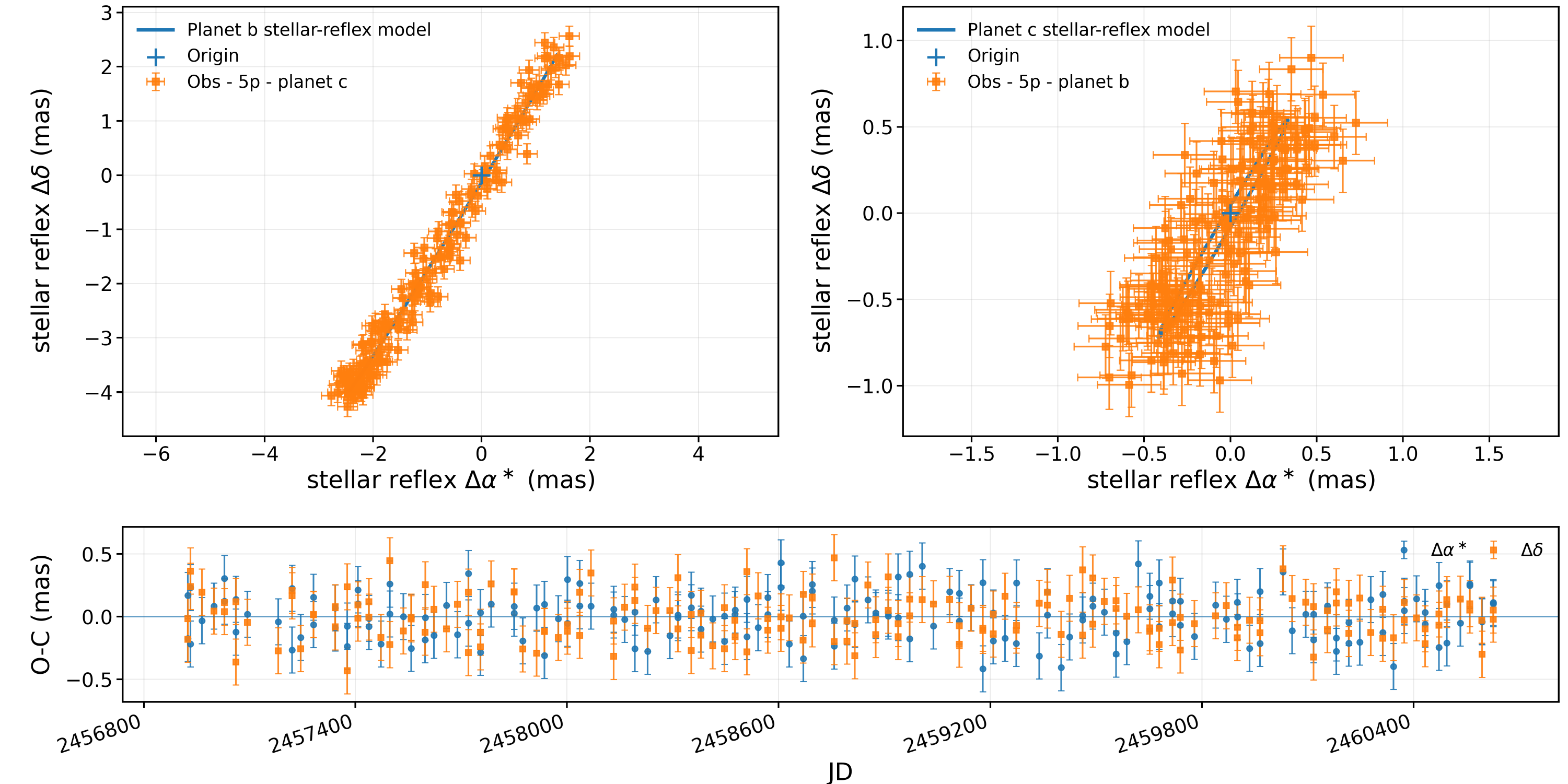}}{\fbox{\parbox{0.9\textwidth}{\centering IMG\_AST\_GJ219\_AST.pdf}}}
\caption{$\beta$~Pictoris AST stellar-reflex diagnostics. 
The upper panels show the isolated stellar-reflex signals of planet~b and 
planet~c after subtracting the fitted five-parameter astrometric baseline and 
the contribution of the other planet. 
The solid curves are the best-fit reflex models, and the square points are the 
corresponding isolated AST measurements. 
The lower panel shows the full-model O--C residuals in $\Delta\alpha^\ast$ and 
$\Delta\delta$. The nearly edge-on orbital inclinations ($i \simeq 90^\circ$)
make the projected sky-plane orbits appear almost linear.}
\label{fig:gj219_ast}
\end{figure*}

The $\beta$~Pictoris example combines simulated two-dimensional AST data with direct-imaging astrometry. 
The orbital elements used in the AST simulation are based on \citet{Feng2022SubstellarCompanions}, with the nodal longitudes set to $31^\circ$ and $\omega_{\rm rel,c}=243.890^\circ$. 
This catalogue provides orbital solutions for nearby substellar companions based on combined radial-velocity, astrometric, and imaging information. 
The IMG measurements used in the fit are taken from the SPHERE/SHINE survey data release of \citet{Chomez2025SHINE}. 
In this example, the fit used 174 AST and 10 IMG measurements.
The fitted parameters are reported in Table~\ref{tab:example_orbital_params}. 
The IMG and sky-plane diagnostics are shown in Figure~\ref{fig:gj219_img}, and the isolated AST time-series diagnostics are shown in Figure~\ref{fig:gj219_ast}.
The companion masses and orbital periods are reasonably recovered, although differences remain in the eccentricity and argument of periastron of $\beta$~Pic~b.
These differences may partly arise from the combination of simulated AST and observed IMG data.
All ten IMG detections are associated with $\beta$~Pic~b, leaving the orbit of $\beta$~Pic~c constrained primarily by AST.

\subsection{Astrometry and Radial Velocities}

\subsubsection{Two-dimensional AST + RV: GJ~3512}

\begin{figure*}[t]
\centering
\IfFileExists{RV_AST_GJ3512_RV.pdf}{\includegraphics[width=0.9\textwidth,
  height=0.70\textheight,
  keepaspectratio]{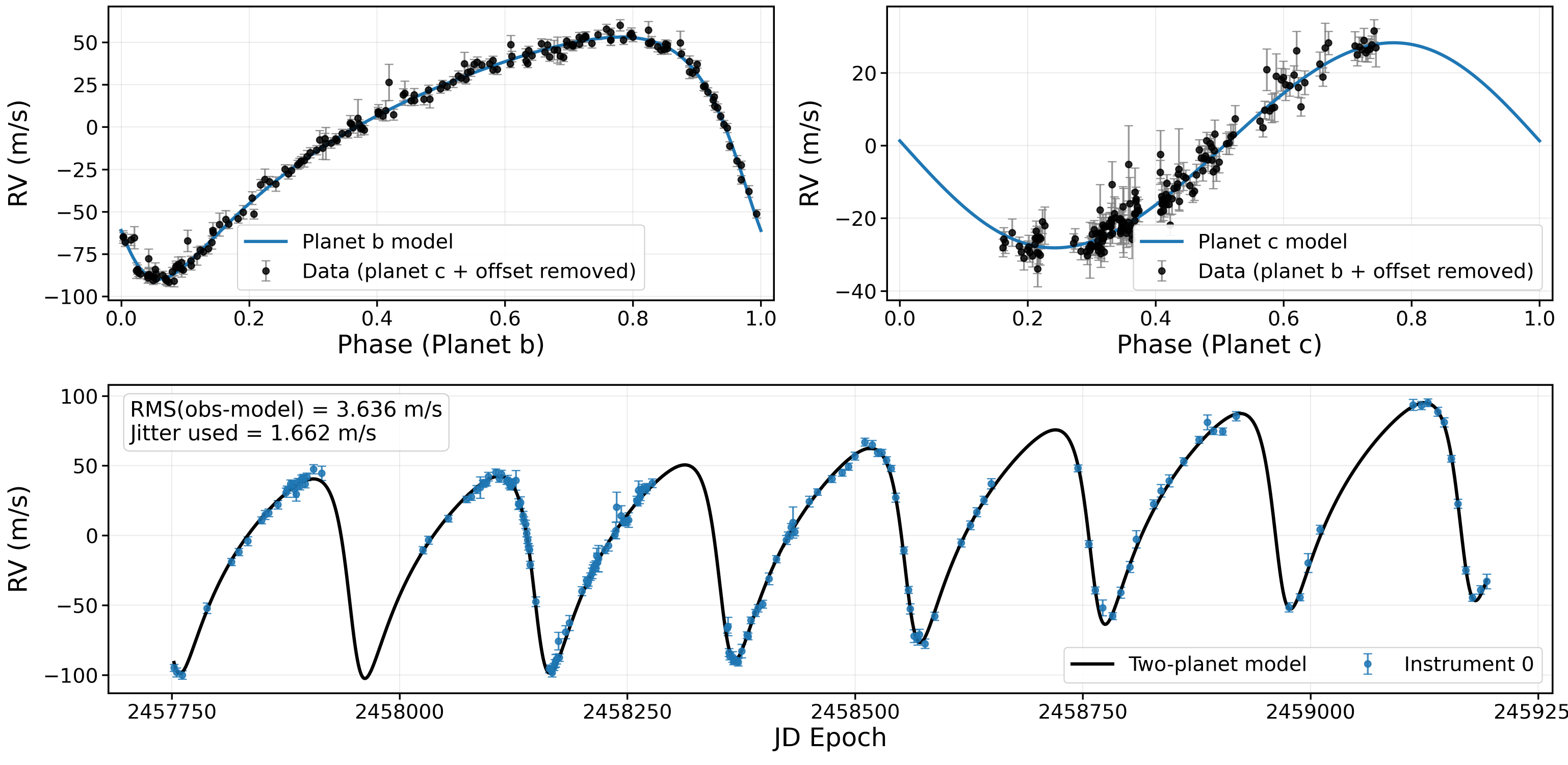}}{\fbox{\parbox{0.9\textwidth}{\centering RV\_AST\_GJ3512\_RV.pdf}}}
\caption{GJ~3512 RV fitting diagnostics. 
The upper panels show the phase-folded RV signals of planet~b and planet~c after 
subtracting the contribution of the other planet and the instrumental offset. 
The lower panel shows the full RV time series and the best-fit two-planet 
Keplerian model. 
The jitter term is 
included in the plotted uncertainties.}
\label{fig:gj3512_rv}
\end{figure*}

\begin{figure*}[t]
\centering
\IfFileExists{RV_AST_GJ3512_AST.pdf}{\includegraphics[width=0.9\textwidth,
  height=0.70\textheight,
  keepaspectratio]{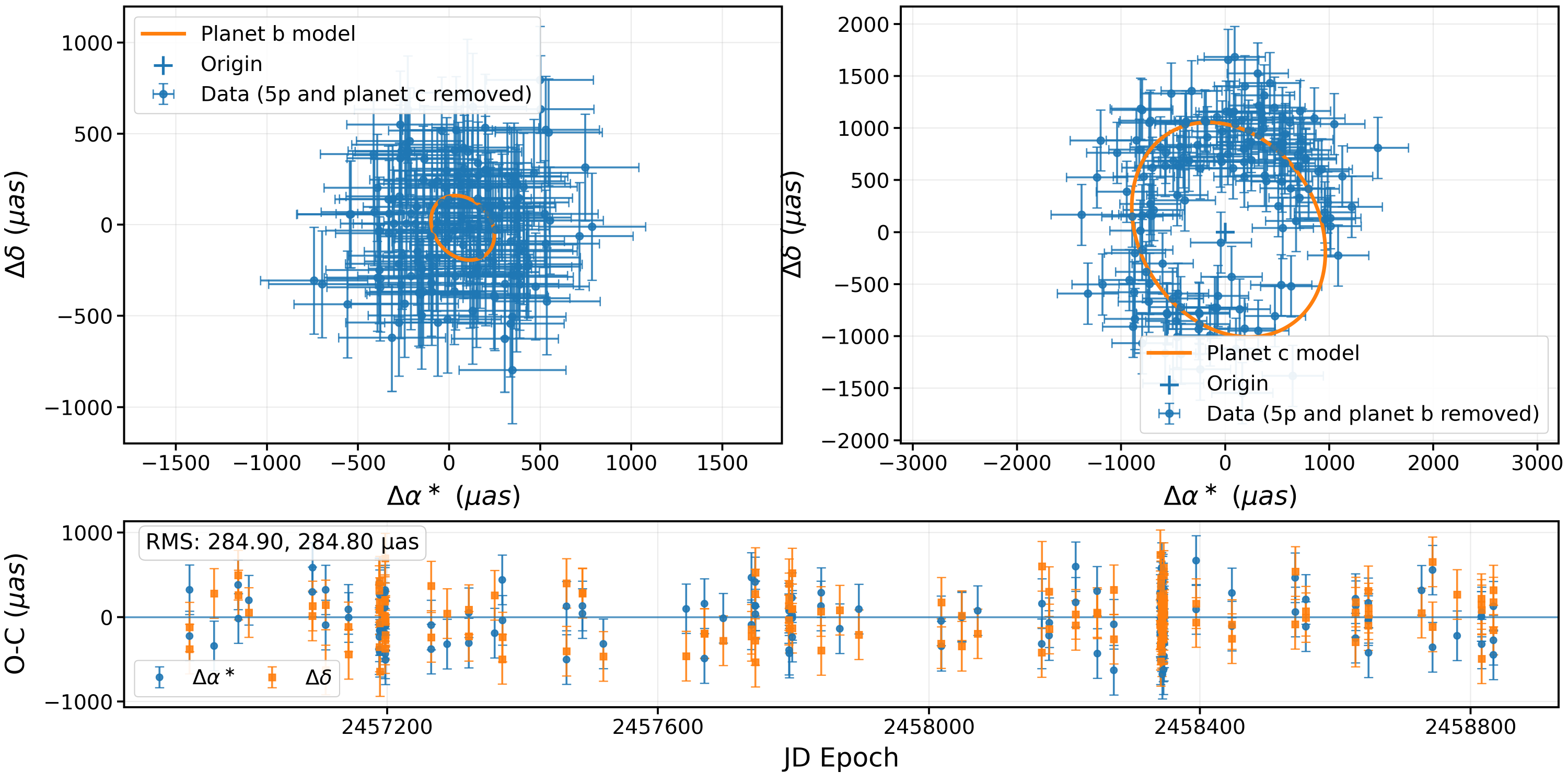}}{\fbox{\parbox{0.9\textwidth}{\centering RV\_AST\_GJ3512\_AST.pdf}}}
\caption{GJ~3512 AST fitting diagnostics. 
The upper panels show the isolated stellar-reflex signals of planet~b and 
planet~c after subtracting the fitted five-parameter astrometric baseline and 
the contribution of the other planet. 
The solid curves are the best-fit astrometric reflex models. 
The lower panel shows the full-model O--C residuals in $\Delta\alpha^\ast$ and 
$\Delta\delta$. }
\label{fig:gj3512_ast}
\end{figure*}

The GJ~3512 example combines simulated two-dimensional AST data with RV measurements. The orbital parameters used for generating the AST data are adopted from the CARMENES analysis of \citet{Morales2025CARMENES}. The RV input uses the CARMENES VIS time series. The CARMENES VIS channel covers 520--960~nm, and the published observations of this system were obtained as part of the CARMENES M-dwarf survey \citep{Morales2025CARMENES}. In this example, the fit used 333 observational data points in total.  The fitted parameters are compared with the reference values in Table~\ref{tab:example_orbital_params}. The RV diagnostics are shown in Figure~\ref{fig:gj3512_rv}, and the astrometric diagnostics are shown in Figure~\ref{fig:gj3512_ast}.
The orbital parameters of GJ~3512~b are well recovered. For the outer planet, the fitted period is longer and the eccentricity is lower than the reference values, possibly reflecting the different observational constraints.
Its low eccentricity also leaves the argument of periastron poorly constrained.

\begin{deluxetable*}{lllccc}
\tabletypesize{\scriptsize}
\tablecaption{Orbital-parameter comparisons in the example cases.\label{tab:example_orbital_params}}
\tablehead{
\colhead{System} & \colhead{Data set} & \colhead{Companion} &
\colhead{Parameter} & \colhead{This work} & \colhead{Reference value}
}
\startdata
\multirow{5}{*}{Gaia-4}
& \multirow{5}{*}{AST-only} & \multirow{5}{*}{b}
& $P$ (days) & $582.104^{+12.034}_{-16.431}$ & $575.9\pm0.9$ \\
 & & & $e$ & $0.202^{+0.226}_{-0.142}$ & $0.319\pm0.012$ \\
 & & & $M_p$ ($M_{\rm J}$) & $11.572^{+1.796}_{-1.524}$ & $10.70\pm0.32$ \\
 & & & $i$ (deg) & $134.712^{+18.299}_{-14.013}$ & $120.5\pm1.6$ \\
 & & & $\omega_{\rm rel}$ (deg) & $338.016^{+76.485}_{-93.969}$ & $22.4\pm3.7$ \\
\hline
\multirow{10}{*}{HD~164604} & \multirow{10}{*}{AL-only}
& \multirow{5}{*}{b}
 & $P$ (days) & $651.768^{+4.774}_{-4.720}$ & $653.9^{+1.5}_{-1.7}$ \\
 & & & $e$ & $0.566^{+0.115}_{-0.114}$ & $0.479^{+0.027}_{-0.021}$ \\
 & & & $M_p$ ($M_{\rm J}$) & $15.022^{+2.297}_{-1.583}$ & $13.2^{+1.8}_{-1.5}$ \\
 & & & $i$ (deg) & $27.817^{+11.192}_{-12.048}$ & $10.6^{+1.4}_{-1.3}$ \\
 & & & $\omega_{\rm rel}$ (deg) & $257.199^{+37.809}_{-108.778}$ & $244.6^{+1.7}_{-2.0}$ \\
\cline{3-6}
 & & \multirow{5}{*}{c}
 & $P$ (days) & $5339.864^{+295.036}_{-239.699}$ & $5387^{+120}_{-127}$ \\
 & & & $e$ & $0.142^{+0.106}_{-0.090}$ & $0.196\pm0.078$ \\
 & & & $M_p$ ($M_{\rm J}$) & $15.764^{+4.641}_{-4.064}$ & $9.5^{+1.2}_{-1.2}$ \\
 & & & $i$ (deg) & $44.123^{+9.017}_{-16.105}$ & $8.6^{+1.3}_{-1.0}$ \\
 & & & $\omega_{\rm rel}$ (deg) & $183.191^{+98.238}_{-134.074}$ & $269^{+12.0}_{-10.0}$ \\
\hline
\multirow{10}{*}{HD~164604} & \multirow{10}{*}{AL+RV} & \multirow{5}{*}{b}
 & $P$ (days) & $653.950^{+1.398}_{-1.433}$ & $653.9^{+1.5}_{-1.7}$ \\
 & & & $e$ & $0.475^{+0.021}_{-0.019}$ & $0.479^{+0.027}_{-0.021}$ \\
 & & & $K$ (m s$^{-1}$) & $76.215^{+1.926}_{-1.594}$ & $76.2^{+2.3}_{-1.8}$ \\
 & & & $i$ (deg) & $10.803^{+0.668}_{-0.593}$ & $10.6^{+1.4}_{-1.3}$ \\
 & & & $\omega_{\rm rel}$ (deg) & $244.311^{+1.676}_{-1.793}$ & $244.6^{+1.7}_{-2.0}$ \\
\cline{3-6}
 & & \multirow{5}{*}{c}
 & $P$ (days) & $5427.703^{+175.462}_{-163.602}$ & $5387^{+120}_{-127}$ \\
 & & & $e$ & $0.176^{+0.047}_{-0.050}$ & $0.196\pm0.078$ \\
 & & & $K$ (m s$^{-1}$) & $19.510^{+1.056}_{-0.949}$ & $19.9^{+1.1}_{-1.0}$ \\
 & & & $i$ (deg) & $8.121^{+0.663}_{-0.577}$ & $8.6^{+1.3}_{-1.0}$ \\
 & & & $\omega_{\rm rel}$ (deg) & $260.295^{+14.925}_{-13.490}$ & $269^{+12.0}_{-10.0}$ \\
\hline
\multirow{10}{*}{HD~206893} & \multirow{10}{*}{AL+IMG}
& \multirow{5}{*}{c}
 & $P$ (days) & $2121.904^{+48.513}_{-75.926}$ & $2090^{+44}_{-37}$ \\
 & & & $e$ & $0.384^{+0.047}_{-0.028}$ & $0.41\pm0.03$ \\
 & & & $M_p$ ($M_{\rm J}$) & $13.124^{+1.117}_{-0.962}$ & $12.7^{+1.2}_{-1.0}$ \\
 & & & $i$ (deg) & $152.236^{+4.420}_{-4.675}$ & $150.9^{+2.9}_{-3.0}$ \\
 & & & $\omega_{\rm rel}$ (deg) & $43.058^{+9.348}_{-10.982}$ & $46\pm8$ \\
\cline{3-6}
 & & \multirow{5}{*}{B}
 & $P$ (days) & $9334.154^{+210.251}_{-166.982}$ & $9350\pm440$ \\
 & & & $e$ & $0.219^{+0.046}_{-0.038}$ & $0.14\pm0.05$ \\
 & & & $M_p$ ($M_{\rm J}$) & $26.398^{+2.584}_{-5.238}$ & $28.0^{+2.2}_{-2.1}$ \\
 & & & $i$ (deg) & $148.584^{+1.466}_{-2.021}$ & $146.8^{+3.3}_{-3.9}$ \\
 & & & $\omega_{\rm rel}$ (deg) & $194.206^{+7.142}_{-8.083}$ & $183\pm10$ \\
\hline
\multirow{10}{*}{$\beta$~Pictoris} & \multirow{10}{*}{AST+IMG}
& \multirow{5}{*}{b}
 & $P$ (days) & $8552.626_{-40.014}^{+86.182}$ & $8617.51^{+91.70}_{-75.38}$ \\
 & & & $e$ & $0.238_{-0.008}^{+0.051}$ & $0.106^{+0.007}_{-0.006}$ \\
 & & & $M_p$ ($M_{\rm J}$) & $13.865_{-0.711}^{+0.997}$ & $11.729^{+2.337}_{-2.135}$ \\
 & & & $i$ (deg) & $88.863_{-0.045}^{+0.044}$ & $89.009\pm0.012$ \\
 & & & $\omega_{\rm rel}$ (deg) & $187.144_{-3.188}^{+0.826}$ & $201.835^{+4.099}_{-4.044}$ \\
\cline{3-6}
 & & \multirow{5}{*}{c}
 & $P$ (days) & $1203.480_{-6.251}^{+6.259}$ & $1192.78^{+5.51}_{-4.43}$ \\
 & & & $e$ & $0.267_{-0.062}^{+0.061}$ & $0.314^{+0.024}_{-0.034}$ \\
 & & & $M_p$ ($M_{\rm J}$) & $10.338_{-0.326}^{+0.346}$ & $10.139^{+1.175}_{-1.031}$ \\
 & & & $i$ (deg) & $91.947_{-1.504}^{+1.522}$ & $88.947^{+0.083}_{-0.091}$ \\
 & & & $\omega_{\rm rel}$ (deg) & $251.792_{-9.978}^{+8.862}$ & $243.890$ \\
\hline
\multirow{10}{*}{GJ~3512} & \multirow{10}{*}{AST+RV} & \multirow{5}{*}{b}
 & $P$ (days) & $203.196^{+0.070}_{-0.073}$ & $203.109^{+0.035}_{-0.034}$ \\
 & & & $e$ & $0.430^{+0.004}_{-0.004}$ & $0.4279^{+0.0036}_{-0.0035}$ \\
 & & & $K$ (m s$^{-1}$) & $71.314^{+0.345}_{-0.341}$ & $71.28^{+0.32}_{-0.31}$ \\
 & & & $i$ (deg) & $41.227^{+6.702}_{-5.202}$ & $36.0^{+27.0}_{-1.2}$ \\
 & & & $\omega_{\rm rel}$ (deg) & $306.705^{+0.732}_{-0.698}$ & $306.8^{+0.62}_{-0.64}$ \\
\cline{3-6}
 & & \multirow{5}{*}{c}
 & $P$ (days) & $2524.606^{+185.857}_{-133.969}$ & $2354^{+36}_{-30}$ \\
 & & & $e$ & $0.048^{+0.035}_{-0.031}$ & $0.089^{+0.012}_{-0.012}$ \\
 & & & $K$ (m s$^{-1}$) & $28.179^{+0.922}_{-0.789}$ & $28.02^{+0.36}_{-0.34}$ \\
 & & & $i$ (deg) & $38.435^{+2.282}_{-2.018}$ & $36.0^{+27.0}_{-1.2}$ \\
 & & & $\omega_{\rm rel}$ (deg) & $249.542^{+20.604}_{-72.235}$ & $230^{+10}_{-10}$ \\
\enddata
\tablecomments{
The fitted values are posterior medians, with uncertainties given by the 16th and 84th percentiles.
For the HD~164604 AL-only fit, companion masses are derived from posterior samples of $P$, the astrometric semi-major axis, and the conditionally recovered parallax, assuming a stellar mass of $0.77\,M_\odot$.
For the AL+RV and AST+RV fits, $K$ is listed instead of $M_p$ because it is the sampled orbital scale parameter.
For fits without RV data, equivalent orbital orientations are expressed using a consistent angular convention. Angular intervals are interpreted modulo $360^\circ$.
Reference values of the argument of periastron are converted to the companion-relative convention where necessary. 
References: \citet{Kanodia2026Gaia4}, \citet{Xiao2026HD164604}, \citet{Hinkley2023HD206893}, \citet{Feng2022SubstellarCompanions}, and \citet{Morales2025CARMENES}, in the order of the systems listed.
}
\end{deluxetable*}

\section{Computational Performance}\label{sec:performance}

We compare the computational performance of \texttt{GLEAM} with \texttt{orbitize!} (v3.2.2)  using the official HD~4747 RV+relative-astrometry example provided with \texttt{orbitize!}\footnote{\url{https://github.com/sblunt/orbitize/tree/main/orbitize/example_data/HD4747.csv}}. \texttt{orbitize!} is an open-source Python package for orbit fitting of
directly imaged companions. It provides a common interface to OFTI and MCMC
samplers and supports joint fits to astrometric and radial-velocity data
\citep{Blunt2020}. The official RV tutorial uses HD~4747 to demonstrate a
joint MCMC fit to radial velocities and relative astrometry, and states that
astrometry+RV fitting is performed with MCMC rather than OFTI.\footnote{\url{https://orbitize.readthedocs.io/en/latest/tutorials/RV_MCMC_Tutorial.html}}
This makes HD~4747 a natural public benchmark for our RV+IMG likelihood.
HD~4747 is a nearby K-dwarf system with a directly imaged brown-dwarf companion.
The reference orbital solution used below is taken from \citet{Feng2021MNRAS}.

We use the same observational information in both runs. The native HD~4747 input file is used for
\texttt{orbitize!}, while the measurements are converted to the corresponding \texttt{GLEAM} RV+IMG format. The data set contains 56 RV measurements and 3 relative-astrometric
epochs. Both codes fit a single-companion Keplerian model using matched prior ranges and equivalent orbital parameterizations. Because our RV+IMG model samples the RV semi-amplitude $K$ whenever RVs are
included, we run \texttt{orbitize!} in its native \texttt{SemiAmp} basis. In
this basis, the RV signal is parameterized directly by $K$, rather than through
a companion mass.  The main fitted orbital variables are therefore the same as
those used in our C implementation: $P$, $e$, $K$, $\tau$, $\omega$, $i$, and
$\Omega$.

The comparison is intended as an end-to-end benchmark of orbit-fitting workflows, rather than an
isolated test of the MCMC algorithms. We therefore match the observational data, prior
ranges, number of independent seeds, parallel resources, nominal sampling
budget, and burn-in treatment. Each code is allowed to operate in its native
workflow: \texttt{GLEAM} uses a compiled C likelihood with an MPI-based
parallel-tempering sampler, whereas \texttt{orbitize!} uses its Python
interface and internal MCMC machinery. 
All computations were performed on a single Linux workstation equipped with an AMD Ryzen 5 9600X
processor (6 physical cores, 12 logical CPUs) and approximately 14\,GiB of system-visible memory.
The benchmark runs used the same number of parallel
processes, with no other user-level computational
jobs running. The quantities reported below should therefore be interpreted as the practical
efficiency of the two software workflows for this specific RV+IMG fitting
problem.

\begin{table*}
\centering
\caption{Runtime and convergence diagnostics and posterior parameter comparison for the HD~4747 RV+IMG benchmark.}
\label{tab:hd4747_benchmark_combined}
\footnotesize

\begin{tabular}{lcc}
\hline
Quantity & \texttt{GLEAM} C code & \texttt{orbitize!} native run \\
\hline
\multicolumn{3}{c}{Matched benchmark configuration} \\
\hline
Nominal sampling budget  &
$2.0\times10^6$ steps per temperature chain &
$2.0\times10^6$ walker steps per temperature \\
parallel-tempering setup & 8 inverse-temperature chains & 8 temperatures \\
Compute resources & 8 MPI ranks & 8 threads \\
\hline
\multicolumn{3}{c}{Primary runtime and convergence diagnostics} \\
\hline
Mean wall time per seed (s) & 44.815 & 2066.721 \\
Mean acceptance fraction & 0.212 & 0.309 \\
Maximum split-$\hat{R}$ & 1.052 & 1.067 \\
Mean RV RMS (m s$^{-1}$) & 4.636 & 4.643 \\
Mean IMG RMS (mas) & 7.088 & 7.399 \\
\hline
\end{tabular}

\vspace{1.0em}

\begin{tabular}{lcccc}
\hline
Parameter & Prior & Reference & \texttt{GLEAM} med. & \texttt{orbitize!} med. \\
\hline
$P$ (d) & $\mathcal{U}(11000,14000)$ & $12137\pm210$ 
& $12802.19_{-392.92}^{+350.55}$ 
& $12614.70_{-322.34}^{+542.65}$\\
$e$ & $\mathcal{U}(0,0.95)$ & $0.732\pm0.002$ 
& $0.73692_{-0.00307}^{+0.00281}$ 
& $0.73574_{-0.00295}^{+0.00370}$ \\
$K$ (m s$^{-1}$) & $\mathcal{U}(0,1000)$ & $703.2\pm10.0$ 
& $715.56_{-11.99}^{+11.31}$ 
& $712.09_{-11.94}^{+14.24}$ \\
$i$ (deg) & uniform in $\cos i$ & $50.6\pm2.0$ 
& $51.61_{-8.07}^{+3.98}$ 
& $51.14_{-7.28}^{+3.89}$ \\
$\omega_{\rm rel}$ (deg) & $\mathcal{U}(0,360)$ & $86.8\pm0.5$ 
& $87.46_{-0.52}^{+0.52}$ 
& $87.78_{-0.53}^{+0.53}$ \\
$\Omega$ (deg) & $\mathcal{U}(0,360)$ & $273.0\pm3.8$ 
& $272.82_{-1.82}^{+1.74}$ 
& $272.22_{-1.78}^{+2.17}$  \\
\hline
\end{tabular}

\vspace{0.8em}

\begin{minipage}{0.98\textwidth}
\footnotesize
\textit{Note.}
The observational data, prior ranges, independent-seed strategy(4 sequential seeds), 
nominal sampling budget, burn-in cut, and computing resources are matched as
closely as possible, while each code is allowed to operate in its native
workflow.  Heated chains are used only for exploration and are not combined as
posterior samples.  The split-$\hat{R}$ values are computed using the native
posterior-sample structure of each sampler: retained $\beta=1$ cold chains for
\texttt{GLEAM}, and cold ensemble walkers for \texttt{orbitize!}.  Thus,
split-$\hat{R}$ is reported as a qualitative check of multi-seed consistency
within each native run, not as a strictly sampler-invariant ranking metric.
The reference values are taken from  \citet{Feng2021MNRAS}.
\end{minipage}

\end{table*}

Table~\ref{tab:hd4747_benchmark_combined} summarize the benchmark results.  
The comparison should not be read as a universal ranking of the two
codes. \texttt{orbitize!} is a general Python package designed for flexible
orbit fitting in the high-contrast imaging community, whereas \texttt{GLEAM} is
a fast C-based Gaia-oriented software package for joint Keplerian fitting of radial velocity, relative astrometry, and absolute astrometry data.  The runtime and split-$\hat{R}$ values in
the upper part of Table~\ref{tab:hd4747_benchmark_combined} summarizes the behaviour of
each code under the adopted native settings. Because the two samplers have
different internal posterior-sample structures, we compare the two codes mainly
through the recovered posterior distributions and best-fit solutions. In particular, the
lower part of Table~\ref{tab:hd4747_benchmark_combined} compares
the posterior medians and credible intervals. The RV and IMG residual
statistics in the
upper part of Table~\ref{tab:hd4747_benchmark_combined} provide an
additional check that both implementations recover comparable physical fits to
the same data.
The orbital periods recovered by \texttt{GLEAM} and \texttt{orbitize!} are mutually consistent within their reported uncertainties, although both posterior medians exceed the
reference value. This difference may reflect the additional Hipparcos--Gaia astrometric constraints used by \citet{Feng2021MNRAS}, which are not included in our benchmark.

\section{Summary and Discussion}\label{sec:summary}


In this work, we present \texttt{GLEAM}, a fast C-based package for Gaia-oriented Keplerian orbit fitting, combining RV, direct-imaging relative astrometry (IMG), two-dimensional absolute astrometry (AST), and one-dimensional along-scan astrometry (AL) within a unified framework. Its key features include analytical marginalization of linear astrometric parameters in AL fits and efficient posterior sampling using the Nii-C parallel-tempering MCMC engine. Gaia-like astrometric simulators are developed for validation. Tests on five planetary systems demonstrate its applicability to joint multi-observable orbit fitting. \texttt{GLEAM} provides initial orbital solutions for Gaia exoplanet candidates and subsequent dynamical analyses.


The independent astrocentric Keplerian approximation is generally adequate for systems in which the companion-to-star mass ratios are small and mutual gravitational perturbations are negligible over the observational time span and at the measurement precision considered. For systems hosting massive companions, a Jacobi-coordinate formulation can provide a more accurate Keplerian description by accounting for the hierarchical structure of the system, even when mutual perturbations are not observationally detectable \citep{LeePeale2003}. When dynamical interactions produce measurable deviations from independent Keplerian motion, a self-consistent N-body model is required to describe the coupled orbital evolution \citep{Rivera2010,Borsato2014,Huang2026}.

Tools such as REBOUND and TRADES are designed for this purpose \citep{Rein2012,Borsato2014}. The recently developed \texttt{Nii-body} framework also combines $N$-body integration with MCMC sampling for dynamical inference from astrometry, radial velocities, transit timing variations, or joint data sets \citep{Jia2026NiiBody}. These methods are essential for strongly interacting systems, while \texttt{GLEAM} is intended to provide fast Keplerian solutions that can serve as initial conditions for later dynamical refinement.


A limitation of this work is that the astrometric tests {presented in Section~\ref{sec:examples}} rely on simulated Gaia-like data.
The simulations incorporate Gaia-like scanning geometries and published performance prescriptions but do not fully reproduce Gaia calibration, attitude reconstruction, covariance structures, or source-dependent systematics.
The results should therefore be interpreted as validation experiments for Gaia-oriented applications rather than analyses of actual Gaia DR4 epoch astrometry.
{For HD~164604 and GJ~3512, we also provide joint fits to Gaia DR4 AL measurements and published RV data in the GitHub repository. 
These examples allow users to assess the performance of \texttt{GLEAM} on observed Gaia epoch astrometry.}
Future work may incorporate inter-epoch correlations and additional calibration and source-dependent uncertainties in Gaia astrometry.

\section*{Data Availability}
The source code and example data are available on GitHub at \url{https://github.com/CHES2023/GLEAM}. Zenodo DOI:
\dataset[doi:10.5281/zenodo.24818351]{https://doi.org/10.5281/zenodo.24818351}.
Software Routines from the IAU SOFA Collection were used. Copyright © International Astronomical Union Standards of Fundamental Astronomy (https://www.iausofa.org). 

\begin{acknowledgements}

We thank the anonymous referee for the helpful comments and suggestions, which improved the manuscript. 
This work is financially supported by the National Natural Science Foundation of China (grant Nos. 12533011,11973094,12033010), the Strategic Priority Research Program on Space Science of the Chinese Academy of Sciences (Grant No. XDA 15020800), and the Foundation of Minor Planets of the Purple Mountain Observatory.

\end{acknowledgements}

\clearpage
\onecolumngrid
\appendix
\setcounter{table}{0}
\renewcommand{\thetable}{A.\arabic{table}}

\section{Input Data Formats}\label{app:input_formats}

This appendix illustrates selected input columns of \texttt{GLEAM}. The model-specific header row and complete data layouts are documented in the generated README files.

\vspace{0.6em}

\begingroup
\footnotesize
\setlength{\tabcolsep}{3.0pt}
\renewcommand{\arraystretch}{1.15}

\begin{center}
\refstepcounter{table}\label{tab:appendix_al_format}
{Table~\thetable.} Input format for one-dimensional along-scan astrometric data.

\vspace{0.35em}
\begin{tabular*}{0.98\textwidth}{@{\extracolsep{\fill}}rrrrrrr}
\hline
\multicolumn{1}{c}{$t$} &
\multicolumn{1}{c}{$\eta_{\rm AL}$} &
\multicolumn{1}{c}{$\sigma_{\rm AL}$} &
\multicolumn{1}{c}{$\psi$} &
\multicolumn{1}{c}{$\sin\psi$} &
\multicolumn{1}{c}{$\cos\psi$} &
\multicolumn{1}{c}{$f_{\rm AL}$} \\
\multicolumn{1}{c}{(JD)} &
\multicolumn{1}{c}{(mas)} &
\multicolumn{1}{c}{(mas)} &
\multicolumn{1}{c}{(rad)} &
\multicolumn{1}{c}{} &
\multicolumn{1}{c}{} &
\multicolumn{1}{c}{} \\
\hline
2457645.207 &  1.545409e+01 & 2.000000e-01 & -7.915388e-01 & -7.114355e-01 &  7.027514e-01 &  6.999096e-01 \\
2457645.281 &  1.546116e+01 & 2.000000e-01 & -7.903800e-01 & -7.106207e-01 &  7.035754e-01 &  6.993022e-01 \\
2457678.683 & -5.939490e+01 & 2.000000e-01 &  7.289015e-01 &  6.660507e-01 &  7.459065e-01 & -5.946618e-01 \\
2457694.936 & -1.390728e+01 & 2.000000e-01 & -3.525805e-01 & -3.453207e-01 &  9.384847e-01 &  3.177755e-01 \\
$\cdots$ & $\cdots$ & $\cdots$ & $\cdots$ & $\cdots$ & $\cdots$ & $\cdots$ \\
\hline
\end{tabular*}
\end{center}

\vspace{0.25em}

\noindent
Here $\eta_{\rm AL}$ is the along-scan centroid position, $\psi$ is the Gaia
scan angle, and $f_{\rm AL}$ is the along-scan parallax factor. The eighth input column is the outlier flag.

\vspace{1.0em}

\begin{center}
\refstepcounter{table}\label{tab:appendix_img_format}
{Table~\thetable.} Input format for direct-imaging astrometric data.

\vspace{0.35em}
\begin{tabular*}{0.88\textwidth}{@{\extracolsep{\fill}}rrrrrrr}
\hline
\multicolumn{1}{c}{$t$} &
\multicolumn{1}{c}{$\Delta\alpha^\ast$} &
\multicolumn{1}{c}{$\Delta\delta$} &
\multicolumn{1}{c}{$\sigma_{\alpha^\ast}$} &
\multicolumn{1}{c}{$\sigma_{\delta}$} &
\multicolumn{1}{c}{ID} &
\multicolumn{1}{c}{$\rho$} \\
\multicolumn{1}{c}{(JD)} &
\multicolumn{1}{c}{(mas)} &
\multicolumn{1}{c}{(mas)} &
\multicolumn{1}{c}{(mas)} &
\multicolumn{1}{c}{(mas)} &
 & \\
\hline
2457474.030 & -113.000 & -170.000 & 1.358382 & 1.521287 & 0 & 0.0 \\
2457494.000 & -109.000 & -165.000 & 1.554467 & 1.678131 & 0 & 0.0 \\
2457647.390 & -79.200 & -116.000 & 0.968769 & 1.081446 & 0 & 0.0 \\
2457675.360 & -78.200 & -109.000 & 1.282557 & 1.397967 & 0 & 0.0 \\
$\cdots$ & $\cdots$ & $\cdots$ & $\cdots$ &
$\cdots$ & $\cdots$ & $\cdots$ \\
\hline
\end{tabular*}
\end{center}
\noindent
The companion ID specifies the associated modeled companion, with zero indicating an unknown association. The coefficient $\rho$ describes the correlation between the two coordinate errors and is set to zero when no correlation is provided.

\vspace{1.0em}

\begin{center}
\refstepcounter{table}\label{tab:appendix_rv_format}
{Table~\thetable.} Input format for radial-velocity data.

\vspace{0.35em}
\begin{tabular*}{0.72\textwidth}{@{\extracolsep{\fill}}rrrr}
\hline
\multicolumn{1}{c}{$t$} &
\multicolumn{1}{c}{RV} &
\multicolumn{1}{c}{$\sigma_{\rm RV}$} &
\multicolumn{1}{c}{Inst. ID} \\
\multicolumn{1}{c}{(JD)} &
\multicolumn{1}{c}{(m s$^{-1}$)} &
\multicolumn{1}{c}{(m s$^{-1}$)} &
\multicolumn{1}{c}{} \\
\hline
2457852.391206 & 14.755870 & 2.773179 & 0 \\
2457856.413141 & 16.282765 & 2.111897 & 0 \\
2457875.388179 & 30.713864 & 2.905601 & 1 \\
2457876.371810 & 32.956567 & 1.965327 & 1 \\
2457880.375487 & 37.006406 & 2.306052 & 1 \\
$\cdots$ & $\cdots$ & $\cdots$ & $\cdots$ \\
\hline
\end{tabular*}
\end{center}

\vspace{1.0em}

\begin{center}
\refstepcounter{table}\label{tab:appendix_ast2d_format}
{Table~\thetable.} Selected input columns for two-dimensional astrometric data.

\vspace{0.35em}
\begin{tabular*}{0.88\textwidth}{@{\extracolsep{\fill}}rrrrr}
\hline
\multicolumn{1}{c}{$t$} &
\multicolumn{1}{c}{$\Delta\alpha^\ast_{\rm obs}$} &
\multicolumn{1}{c}{$\Delta\delta_{\rm obs}$} &
\multicolumn{1}{c}{$\sigma_{\alpha^\ast}$} &
\multicolumn{1}{c}{$\sigma_{\delta}$} \\
\multicolumn{1}{c}{(JD)} &
\multicolumn{1}{c}{(rad)} &
\multicolumn{1}{c}{(rad)} &
\multicolumn{1}{c}{(mas)} &
\multicolumn{1}{c}{(mas)} \\
\hline
2457628.575 & -5.169874e-05 &  7.104119e-05 & 1.830376e-01 & 1.830376e-01 \\
2457628.752 & -5.193295e-05 &  7.098963e-05 & 1.830376e-01 & 1.830376e-01 \\
2457628.826 & -5.203376e-05 &  7.097017e-05 & 1.830376e-01 & 1.830376e-01 \\
2457629.002 & -5.226682e-05 &  7.091906e-05 & 1.830376e-01 & 1.830376e-01 \\
$\cdots$ & $\cdots$ & $\cdots$ & $\cdots$ & $\cdots$ \\
\hline
\end{tabular*}
\end{center}

\vspace{0.25em}

\noindent
In the direct-imaging table, $\Delta\alpha^\ast$ is positive toward the east and
$\Delta\delta$ is positive toward the north. In the two-dimensional astrometric
table, $\Delta\alpha^\ast_{\rm obs}$ and $\Delta\delta_{\rm obs}$ are the
observed tangent-plane offsets.

\endgroup
\clearpage

\bibliographystyle{aasjournalv7}
\bibliography{ms}

\end{document}